\documentclass[11pt]{amsart}

\usepackage[utf8]{inputenc}
\usepackage[T1]{fontenc}
\usepackage{lmodern}
\usepackage[a4paper,margin=3cm]{geometry}

\usepackage{amsmath,amssymb,amsfonts,amsthm,mathtools}
\usepackage{mathrsfs}
\usepackage{braket}

\usepackage{enumitem}
\usepackage{listings}
\usepackage{algorithm}
\usepackage{algpseudocode}

\usepackage{array,booktabs,tabularx}
\usepackage{graphicx}
\usepackage{pdflscape}
\usepackage[table]{xcolor} 
\usepackage{tikz-cd}
\usepackage{float}
\usepackage{placeins}
\definecolor{linkblue}{RGB}{25,70,145}
\usepackage[
  colorlinks=true,
  linkcolor=linkblue,
  citecolor=linkblue,
  urlcolor=linkblue,
  filecolor=linkblue,
  pdfborder={0 0 0}
]{hyperref}

\usepackage[nameinlink,noabbrev]{cleveref}
\definecolor{depthone}{RGB}{235,243,248}
\definecolor{depthtwo}{RGB}{243,240,249}
\definecolor{depththree}{RGB}{237,247,241}

\newcolumntype{Y}{>{\raggedright\arraybackslash}X}
\newcolumntype{C}[1]{>{\centering\arraybackslash}p{#1}}

\theoremstyle{plain}
\newtheorem{theorem}{Theorem}[section]
\newtheorem{proposition}[theorem]{Proposition}

\newtheorem{lemma}[theorem]{Lemma}

\theoremstyle{definition}
\newtheorem{definition}[theorem]{Definition}

\newtheorem{example}[theorem]{Example}

\theoremstyle{remark}
\newtheorem{remark}[theorem]{Remark}

\newcommand{\C}{\mathbb C}
\newcommand{\Pj}{\mathbb P}
\newcommand{\Vn}{\mathcal{H}_n}
\newcommand{\V}{\mathcal{H}}

\newcommand{\Seg}{\Sigma_n}

\newcommand{\rank}{\operatorname{rank}}
\newcommand{\Ker}{\operatorname{Ker}}

\title{Osculatory Depth and Contact Loci of Multiqubit States}

\author{Charlie Petitjean}

\address{Université Bourgogne Europe, CNRS, IMB (UMR 5584), F-21000 Dijon, France}
\email{charlie.petitjean@ube.fr}

\author{Frédéric Holweck}

\address{Laboratoire Interdisciplinaire Carnot de Bourgogne, UMR 6303 CNRS, University of Technology of Belfort-Montbéliard, 90010 Belfort Cedex, France}
\address{Department of Mathematics and Statistics, Auburn University, Auburn, AL, USA}
\email{frederic.holweck@utbm.fr}

\date{}

\begin{document}

\begin{abstract}
We introduce a new geometric invariant of pure multiqubit states, called the \emph{osculatory depth}, using the higher-order dual filtration of the Segre variety of fully separable states. By exploiting the symplectic self-duality of the local two-dimensional representations, we establish an order-reversing correspondence between higher duals and osculating varieties. We show that the osculatory depth is equal to the maximal multiplicity of the hyperplane section defined by the state along the Segre variety, minus one. We refine this invariant by higher contact loci, obtained from the successive jet equations of the hyperplane section and encoding the separable points where a prescribed contact order is achieved. Closed formulas are derived for separable, W, GHZ, and Dicke states. An exact affine-chart algorithm is then used to compute the contact filtration for the eight four-qubit nullcone orbit types, up to qubit permutations, and for five selected five-qubit states. 
\end{abstract}
\maketitle

\setcounter{tocdepth}{1}
\tableofcontents

\section{Introduction}
\label{sec:introduction}

The classification of multiqubit entangled states under stochastic local operations and classical communication (SLOCC) is a fundamental problem in quantum information theory. In the early 2000s, the work of D\"ur, Vidal, and Cirac \cite{dur2000three}, together with that of other groups \cite{acin2000generalized,acin2001classification}, brought to the attention of the quantum information community the fact that, already for three qubits, multipartite pure-state entanglement exhibits inequivalent behaviors under invertible local transformations. Mathematically, this leads to the problem of classifying tensors in $\Vn=(\C^2)^{\otimes n}$
under the action of the SLOCC group $G=\operatorname{SL}_2(\C)^{\times n}.$\\
Projectively, the orbits of \(\operatorname{GL}_2(\mathbb C)^{\times n}\) coincide with those of \(\operatorname{SL}_2(\mathbb C)^{\times n}\). We work with the latter group because the alternating form on each local qubit space is then strictly invariant, so that the identification \(\mathcal H_n\simeq\mathcal H_n^\vee\) is \(G\)-equivariant.

For \(n=3\), this classification problem had already appeared, in various forms, in the mathematical literature \cite{le1881theorie,schwartz1922binare,ehrenborg1999canonical,gelfand1994}. For larger values of \(n\), however, a complete orbit classification quickly becomes intractable. One elementary indication of this difficulty is the exponential growth of the dimension of the Hilbert space, compared with the linear growth of the dimension of the SLOCC group.

This provides one motivation for introducing tools from algebraic geometry in order to obtain coarser, but geometrically meaningful, classifications. Instead of individual SLOCC orbits, one considers SLOCC-invariant algebraic varieties, that is, subsets of the projective space $\Pj(\mathcal{H}_n)$, the space of directions in $\Vn$, defined by homogeneous polynomial equations.

The fundamental SLOCC-invariant variety in this setting is the variety of fully separable states. For  \(v\in V\), let us denote by \([v]\in\Pj(V)\) the point in the projective space represented by a nonzero vector \(v\in V\). Consider the Segre embedding
\[
\operatorname{Seg}:
(\Pj^1)^{\times n}
\longrightarrow
\Pj(\mathcal{H}_n),
\]
defined by
\[
\operatorname{Seg}
\bigl([\phi_1],\ldots,[\phi_n]\bigr)
=
[\phi_1\otimes\cdots\otimes\phi_n].
\]
Its image, $
\Sigma_n
=
\operatorname{Seg}\bigl((\Pj^1)^{\times n}\bigr),
$ parametrizes rank-one tensors, and hence fully separable \(n\)-qubit pure states. The Segre variety \(\Sigma_n\) is a single SLOCC orbit in projective space. It is also an algebraic variety; its defining ideal is generated by the \(2\times2\) minors of suitable flattenings of the tensor.

Starting from \(\Sigma_n\), one can construct other algebraic varieties in a natural geometric way, and these constructions inherit SLOCC invariance. For instance, given two points \([x],[y]\in\Sigma_n\), let $\langle [x],[y]\rangle\simeq\Pj^1_{xy}$ denote the projective line spanned by them. The second secant variety of \(\Sigma_n\) is defined as
\[
\sigma_2(\Sigma_n)
=
\overline{
\bigcup_{[x],[y]\in\Sigma_n}
\langle[x],[y]\rangle
}.
\]
By construction, \(\sigma_2(\Sigma_n)\) is SLOCC invariant. Moreover, it is the closure of the projective SLOCC orbit of the \(n\)-qubit GHZ state \cite{holweck2016classification}:
\[
\sigma_2(\Sigma_n)
=
\overline{
G\cdot[\operatorname{GHZ}_n]
}.
\]
More generally, higher secant varieties are obtained by taking the Zariski closure of the union of projective spaces spanned by several points of \(\Sigma_n\). They provide a classical geometric stratification of tensor spaces \cite{landsberg2011tensors,zak1993tangents}. In quantum information theory, the use of secant varieties  to distinguish entanglement classes was proposed in \cite{heydari2008geometrical} and further developed in \cite{holweck2012geometric,gharahi2020fine}.

Another fundamental construction is based on projective duality. Let $\mathcal{H}_n^\vee
=
\operatorname{Hom}(\mathcal{H}_n,\C)$ denote the dual vector space. For a nonzero linear form
\(\varphi\in\mathcal{H}_n^\vee\), let
\[
H_\varphi
=
\bigl\{
[\psi]\in\Pj(\mathcal{H}_n)
\ \big|\ 
\varphi(\psi)=0
\bigr\}
\]
be the corresponding projective hyperplane. If
\(X\subset\Pj(\mathcal{H}_n)\) is a smooth projective variety, its dual variety is defined by
\[
X^\vee
=
\overline{
\left\{
[\varphi]\in\Pj(\mathcal{H}_n^\vee)
\ \middle|
\exists\,x\in X,\;
T_xX\subset H_\varphi
\right\}
}
\subset
\Pj(\mathcal{H}_n^\vee),
\]
where \(T_xX\) denotes the embedded projective tangent space to \(X\) at \(x\).

When \(X^\vee\) is a hypersurface, an equation defining it is called the \(X\)-discriminant. Geometrically, \(X^\vee\) parametrizes hyperplanes whose intersection with \(X\) fails to be transverse. In the particular case
\[
X=\Sigma_n=\operatorname{Seg}\bigl((\Pj^1)^{\times n}\bigr),
\]
the dual variety is a hypersurface for \(n\geq2\), and its defining polynomial is  the hyperdeterminant of format
\[
2\times2\times\cdots\times2.
\]
Cayley introduced the first nontrivial example, the \(2\times2\times2\) hyperdeterminant, as a multidimensional analogue of the ordinary determinant; the general theory of hyperdeterminants and discriminants was subsequently developed systematically in \cite{gelfand1994}.

Because the standard representation of \(\operatorname{SL}_2(\C)\) is self-dual, there is a natural \(G\)-equivariant identification
\[
\mathcal{H}_n\simeq\mathcal{H}_n^\vee,
\]
obtained by tensoring the invariant alternating forms on the individual qubit spaces. Through this identification, the hyperdeterminant may be regarded as a homogeneous SLOCC-invariant polynomial on \(\mathcal{H}_n\). The hyperdeterminant hypersurface, its singular locus, and the irreducible components of that singular locus therefore provide a natural hierarchy of SLOCC-invariant algebraic subsets of the projectivized Hilbert space. This point of view was introduced in quantum information theory by Miyake \cite{miyake2003classification} and subsequently developed in, among others, \cite{holweck2012geometric,holweck2014singularity,holweck2016three}.

The purpose of the present work is to extend this approach beyond ordinary projective duality. More precisely, we investigate the stratification of the multiqubit Hilbert space induced by higher-order dual varieties and by the geometry of their contact loci. To each state we associate an \emph{osculatory depth}, measuring the order of contact of the corresponding hyperplane with the Segre variety, together with a contact locus recording where this maximal contact occurs. We show that these constructions provide new geometric quantities that are invariant under SLOCC and can therefore be used to distinguish multipartite entanglement classes. It is not an entanglement monotone and is not intended to quantify an operational quantum resource. In particular, no monotonicity under deterministic or stochastic LOCC transformations is claimed. Its meaning is instead projective-geometric: it measures the maximal order of contact between the hyperplane associated with a state and the Segre variety of fully separable states. The higher contact loci refine this numerical information by recording the geometry, and when retained the scheme structure, of the separable points at which the prescribed contact order occurs. These invariants should therefore be viewed as complements to polynomial SLOCC invariants, normal forms, tensor-rank stratifications, and orbit-closure methods, rather than as operational measures of entanglement.

Recent work has associated multiaffine generating polynomials with quantum states whose computational-basis support is the set of bases of a matroid, with applications to entanglement, duality, and local measurements \cite{huang2026quantum}. Our construction is formally related to this approach through a signed reciprocal transformation. However, our purpose is different: we interpret the resulting multiaffine polynomials as local equations of hyperplane sections of the Segre variety and study their jets and higher-order contact loci.

The paper is organized as follows. In Section~\ref{sec:duals}, we introduce higher-order dual varieties, following the ideas of \cite{piene1983note}, and define the osculatory depth of a multiqubit state. In Section~\ref{sec:contact}, we introduce the corresponding contact loci and establish their behavior under SLOCC transformations. Section~\ref{sec:asymptotic} is dedicated to asymptotic results regarding the states $GHZ_n, W_n$ and the Dicke states. In Section~\ref{sec:results}, we apply our framework to
four- and five-qubit states, beginning with an algorithmic
procedure for computing osculatory depth and contact loci
in Subsection~\ref{subsec:algorithm}. Finally,
Section~\ref{sec:conclusion} summarizes our findings
and discusses directions for future research.

\subsection{Notation}
\label{subsec:notation}

For the $i$-th copy of \(\C^2\), fix a basis $e_0^{(i)},\ e_1^{(i)}$. The corresponding computational basis of \(\Vn\) is naturally indexed by the subsets of $[n]=\{1,\ldots,n\}$.

For a subset \(I\subset[n]\), define
\[
e_I
=
e_{\epsilon_1}^{(1)}
\otimes\cdots\otimes
e_{\epsilon_n}^{(n)},
\]
where
\[
\epsilon_i=
\begin{cases}
1,& i\in I,\\
0,& i\notin I.
\end{cases}
\]

Thus,
\[
e_\varnothing
=
e_0^{(1)}\otimes\cdots\otimes e_0^{(n)},
\qquad
e_{[n]}
=
e_1^{(1)}\otimes\cdots\otimes e_1^{(n)}.
\]
With this indexing convention, a general \(n\)-qubit state can be written as
\[
\psi
=
\sum_{I\subset[n]}a_Ie_I.
\]

In the usual quantum information notation we have $e_I=\ket{\epsilon_1\epsilon_2\dots\epsilon_n}$.
Since we work projectively, no normalization condition is imposed on \(\psi\).

A nonzero state therefore determines a point  $[\psi]\in\Pj(\Vn)$,
whose homogeneous coordinates in the computational basis are denoted by $
(a_I)_{I\subset[n]}.
$

In these coordinates, the Segre embedding is given by
\[
\operatorname{Seg}
\left(
[u_1:v_1],\ldots,[u_n:v_n]
\right)
=
\left[
\bigotimes_{i=1}^n
\left(
u_i e_0^{(i)}+v_i e_1^{(i)}
\right)
\right].
\]
Thus, if \((x_I)_{I\subset[n]}\) denote the homogeneous coordinates on
\(\Pj(\Vn)\), then
\[
x_I
=
\prod_{i\in I}v_i
\prod_{i\notin I}u_i.
\]

We will also make use of the natural self-duality of the standard
\(\operatorname{SL}_2(\C)\)-module. For each qubit space, let
\[
\omega_i:\C^2\times\C^2\longrightarrow\C
\]
be the invariant symplectic form defined by
\[
\omega_i(e_0^{(i)},e_1^{(i)})=1, \omega_i(e_1^{(i)},e_0^{(i)})=-1 \text{ and } \omega_i(e_j^{(i)},e_j^{(i)})=0.
\]
The tensor product
\[
\omega
=
\omega_1\otimes\cdots\otimes\omega_n
\]
defines a nondegenerate bilinear pairing on \(\Vn\), and hence a
\(G\)-equivariant linear isomorphism
\[
\flat:\Vn\longrightarrow\Vn^\vee,
\qquad
\psi\longmapsto\psi^\flat=\omega(\psi,\cdot).
\]

If \(\{e_I^\vee\}_{I\subset[n]}\) denotes the basis of \(\Vn^\vee\)
dual to the computational basis, then
\[
e_I^{\flat}
=
(-1)^{|I|}e_{I^c}^\vee,
\]
where $I^c=[n]\setminus I$.

In what follows, for $[\varphi]\in\Pj(\Vn^\vee)$,
we denote by
\[
H_\varphi
=
\bigl\{
[\psi]\in\Pj(\Vn)
\ \big|\
\varphi(\psi)=0
\bigr\}
\]
the corresponding hyperplane and by
\[
s_\varphi
=
\Sigma_n\cap H_\varphi
\]
the corresponding hyperplane section of the Segre variety.

Using the \(G\)-equivariant identification
\(\flat:\Vn\simeq\Vn^\vee\), we will also associate a hyperplane and a
hyperplane section with a state \([\psi]\in\Pj(\Vn)\). With a slight
abuse of notation, we set
\[
H_\psi:=H_{\psi^\flat},
\qquad
s_\psi:=s_{\psi^\flat}.
\]

\section{Stratification by Higher Duals and Osculatory Depth}
\label{sec:duals}

Projective duality is a classical construction in algebraic geometry. In this section, we recall the notion of higher-order dual varieties introduced by Piene \cite{piene1983note}, following also the framework developed in \cite{dickenstein2014higher,dickenstein2017higher}. We then specialize these constructions to the Segre variety of fully separable \(n\)-qubit states and introduce the notion of \emph{osculatory depth}.

Throughout this section, \(V\) denotes a complex vector space and $X\subset \Pj(V)$ a projective variety.

\subsection{Higher-order dual varieties}

We begin by recalling the classical incidence construction underlying projective duality.

\begin{definition}[Conormal incidence variety]
Let \(X_{\mathrm{reg}}\) denote the smooth locus of \(X\). The conormal incidence variety of \(X\) is
\[
\mathcal I(X)
=
\overline{
\left\{
(x,[\varphi])\in X_{\mathrm{reg}}\times\Pj(V^\vee)
\;\middle|\;
T_xX\subset H_\varphi
\right\}
}
\subset
\Pj(V)\times\Pj(V^\vee),
\]
where
\[
H_\varphi
=
\{[v]\in\Pj(V)\mid \varphi(v)=0\}.
\]
\end{definition}

There are two natural projections,
\[
\pi_1:\mathcal I(X)\longrightarrow X,
\qquad
\pi_2:\mathcal I(X)\longrightarrow\Pj(V^\vee),
\]
given respectively by
\[
\pi_1(x,[\varphi])=x,
\qquad
\pi_2(x,[\varphi])=[\varphi].
\]
By construction,
\[
\pi_1(\mathcal I(X))=X,
\qquad
\pi_2(\mathcal I(X))=X^\vee,
\]
where \(X^\vee\) denotes the classical projective dual variety.

\begin{figure}[ht]
\centering
\[
\begin{tikzcd}[column sep=3.5em,row sep=2em]
& \mathcal I(X)
\arrow[dl, "\pi_1"']
\arrow[dr, "\pi_2"] & \\
X && X^\vee\subset\Pj(V^\vee).
\end{tikzcd}
\]
\caption{The conormal incidence variety and its two natural projections.}
\label{fig:incidence-projections}
\end{figure}
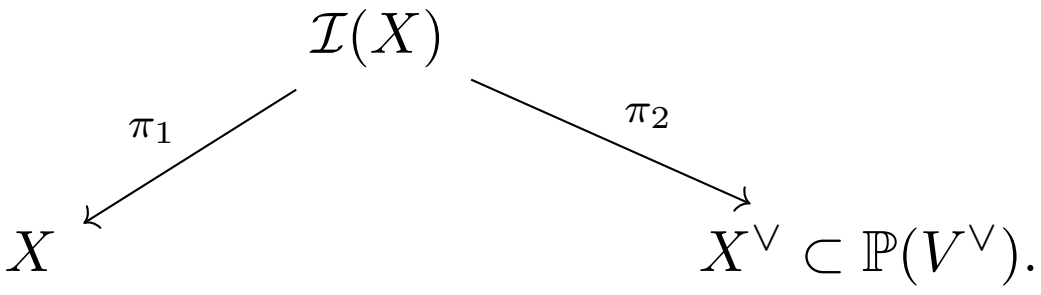

Higher-order duality is obtained by replacing tangent spaces with osculating spaces. We therefore first recall their definition.

\begin{definition}[Osculating space]
\label{def:osculating-space}
Let \(X\subset\Pj(V)\) be a smooth projective variety of dimension \(d\), let \(p\in X\), and let
\[
\widehat{x}:(\C^d,0)\longrightarrow V
\]
be an affine lift of a local parametrization of \(X\) around \(p\), with $[\widehat{x}(0)]=p$.

For an integer \(k\geq0\), the \(k\)-th osculating space of \(X\) at \(p\) is
\[
T_p^kX
:=
\Pj\left(
\operatorname{Span}
\left\{
\frac{\partial^{|\alpha|}\widehat{x}}
{\partial t^\alpha}(0)
\;\middle|\;
|\alpha|\leq k
\right\}
\right)
\subset\Pj(V),
\]
where \(\alpha\) ranges over all multi-indices. In particular, $T_p^0X=\{p\}, T_p^1X=T_pX$.
\end{definition}

\begin{remark}[Intrinsic character]
\label{rem:local-nature-osculating-spaces}
Although Definition~\ref{def:osculating-space} is expressed in local coordinates, the resulting projective subspace is intrinsic to the embedded variety. A change of local coordinates or of affine lift modifies the derivatives only by invertible linear combinations and lower-order terms already contained in the span. Equivalently, \(T_p^kX\) can be defined as the projectivization of the image of the \(k\)-jet evaluation map. This is the formulation commonly used in the general theory of higher-order dual varieties.
\end{remark}


The union of the \(k\)-th osculating spaces defines another natural projective variety.

\begin{definition}[Osculating variety]
Let \(X\subset\Pj(V)\) and let \(k\geq0\). The \(k\)-th osculating variety of \(X\) is
\[
\tau_k(X)
=
\overline{
\bigcup_{x\in X_{\mathrm{reg}}}T_x^kX
}.
\]
By convention, \(\tau_0(X)=X\), while \(\tau_1(X)=\tau(X)\) is the usual tangential variety.
\end{definition}

The conormal incidence construction admits a direct higher-order analogue.

\begin{definition}[Osculatory incidence variety]
\label{def:osculatory-incidence-variety}
Let \(X\subset\Pj(V)\) be a projective variety and let \(k\geq1\). The \(k\)-th osculatory incidence variety is
\[
\mathcal I_k(X)
=
\overline{
\left\{
(p,[\varphi])
\in
X_{\mathrm{reg}}\times\Pj(V^\vee)
\;\middle|\;
T_p^kX\subset H_\varphi
\right\}
}.
\]
The two natural projections are denoted by
\[
\pi_1:\mathcal I_k(X)\longrightarrow X,
\qquad
\pi_2:\mathcal I_k(X)\longrightarrow\Pj(V^\vee).
\]
The first projection records the point of higher-order contact, while the second records the corresponding hyperplane.
\end{definition}

\begin{definition}[Higher-order dual variety]
The \(k\)-th dual variety of \(X\) is defined by
\[
X^{(k)}
:=
\pi_2\bigl(\mathcal I_k(X)\bigr)
=
\overline{
\left\{
[\varphi]\in\Pj(V^\vee)
\;\middle|\;
T_x^kX\subset H_\varphi
\text{ for some }x\in X_{\mathrm{reg}}
\right\}
}.
\]
\end{definition}

The varieties \(X^{(k)}\) are the higher-order dual varieties introduced by Piene \cite{piene1983note}. For \(k=1\), one recovers the classical dual variety, $X^{(1)}=X^\vee$.


Since
\[
T_x^kX\subset T_x^{k+1}X,
\]
one immediately obtains the descending filtration
\[
\Pj(V^\vee)
\supset
X^{(1)}
\supset
X^{(2)}
\supset
X^{(3)}
\supset\cdots.
\]

\subsection{Higher duality for the Segre variety}

We now specialize to the variety of fully separable \(n\)-qubit states
\[
\Sigma_n
=
\operatorname{Seg}\bigl((\Pj^1)^{\times n}\bigr)
\subset
\Pj(\Vn)=\Pj((\C^2)^{\otimes n}).
\]

Let us first compute the dimension of  $T^{k} _x \Seg$ for $[x]\in \Seg$. By the action of $G$, one may consider, without loss of generality, that  $[x]=[e_\varnothing]\in\Sigma_n$.

A local affine parametrization of \(\widehat{\Sigma_n}\) around \(e_\varnothing\) is
\[
\widehat{x}(t_1,\ldots,t_n)
=
\bigotimes_{i=1}^n
\left(
e_0^{(i)}+t_i e_1^{(i)}
\right)
=
\sum_{I\subset[n]}
\left(
\prod_{i\in I}t_i
\right)e_I.
\]
Since every coordinate function is square-free in the variables
\(t_1,\ldots,t_n\), its derivatives are particularly simple. One obtains
\[
\widehat{T_{e_\varnothing}^k\Sigma_n}
=
\operatorname{Span}
\{e_I\mid |I|\leq k\},
\]
and therefore
\begin{equation}
\label{eq:dim-osculating-segre}
\dim T_{e_\varnothing}^k\Sigma_n
=
\sum_{j=0}^k\binom nj-1
=
\sum_{j=1}^k\binom nj.
\end{equation}

Recall from Section~\ref{subsec:notation} the \(G\)-equivariant identification $\flat:\Vn\simeq\Vn^\vee$ induced by the invariant bilinear pairing \(\omega\). In particular, the computational basis is paired according to complementary subsets, i.e.  $\omega(e_I,e_J)\neq0
\Leftrightarrow
J=I^c$.
This observation provides the link between the osculating and higher-dual filtrations of the Segre variety.

The multilinear structure of the Segre embedding then yields the following complementary relation between osculating spaces.

\begin{lemma}
\label{lem:orthogonal-osculating}
For every \(x\in\Sigma_n\) and \(0\leq k\leq n-1\),
\[
\left(
\widehat{T_x^k\Sigma_n}
\right)^\perp
=
\widehat{T_x^{\,n-k-1}\Sigma_n},
\]
where orthogonality is taken with respect to \(\omega\).
\end{lemma}

\begin{proof}
It is enough, by \(G\)-equivariance, to consider
\(x=[e_\varnothing]\). From
\[
\widehat{T_{[e_\varnothing]}^k\Sigma_n}
=
\operatorname{Span}
\{e_I\mid |I|\leq k\}
\]
and the relation $\omega(e_I,e_J)\neq0
\Leftrightarrow
J=I^c$
a basis vector \(e_J\) belongs to the orthogonal complement if and only if $|J^c|>k$.

Equivalently, $|J|\leq n-k-1$. Hence
\[
\left(
\widehat{T_{[e_\varnothing]}^k\Sigma_n}
\right)^\perp
=
\operatorname{Span}
\{e_J\mid |J|\leq n-k-1\}
=
\widehat{T_{[e_\varnothing]}^{\,n-k-1}\Sigma_n}.
\]
\end{proof}

This immediately identifies the higher dual filtration with the osculating filtration.

\begin{proposition}
\label{prop:tau-sigma}
For \(0\leq k\leq n-2\), the \(G\)-equivariant identification $\Pj(\Vn)\simeq\Pj(\Vn^\vee)$ induced by \(\flat\) identifies
\[
\tau_k(\Sigma_n)
\simeq
\Sigma_n^{(n-k-1)}.
\]
Moreover,
\[
\dim\Sigma_n^{(k)}
=
n+\sum_{j=1}^{n-k-1}\binom nj,
\text{ with }1\leq k\leq n-1.
\]

and consequently
\[
\dim\tau_k(\Sigma_n)
=
n+\sum_{j=1}^k\binom nj, \text{ with }
0\leq k\leq n-2.
\]
In particular, $\Sigma_n^{(n-1)}\simeq\Sigma_n$.
\end{proposition}

\begin{proof}
Let \([\psi]\in\Pj(\Vn)\). By Lemma~\ref{lem:orthogonal-osculating}, $T_x^{n-k-1}\Sigma_n\subset H_\psi$
if and only if
$
\psi\in
\left(
\widehat{T_x^{n-k-1}\Sigma_n}
\right)^\perp
=
\widehat{T_x^k\Sigma_n}$.

Therefore
\[
[\psi]\in\tau_k(\Sigma_n)
\Leftrightarrow
[\psi^\flat]\in\Sigma_n^{(n-k-1)},
\]
which proves the first assertion.

Let us now prove that $\dim(\Seg^{(k)})=n+\sum_{j=1}^{n-k-1} \binom{n}{j}$. Recall that $T_{[e_{\emptyset}]} ^k \Seg=\Pj(\text{Span}\{e_I, |I|\leq k\})$, thus the degree of freedom in the choice for $H$ such that $H\supset T_{[e_{\emptyset}]} ^k \Seg$ is
$$\text{dim}(\text{Span}\{e_{I^c}, |I|\leq k\}-1)=\sum_{j=0}^{n-k-1} \binom{n}{j}-1=\sum_{j=1}^{n-k-1}\binom{n}{j}.$$
It follows that $\text{dim}(\mathcal{I}_k)=n+\sum_{j=1}^{n-k-1} \binom{n}{j}$ proving that $\text{dim}(\Seg^{(k)})\leq n+\sum_{j=1}^{n-k-1} \binom{n}{j}$ with equality if $\pi_2$ is generically finite onto its image, i.e. if $\Seg^{(k)}$ is non-defective. In the present case, generic finiteness follows directly from the square-free parametrization of the Segre embedding: modulo the $k$-th osculating space, the differential in the $n$ base directions specializes to the incidence matrix between the elements of $[n]$ and its $(n-k)$-subsets, which has rank $n$. The dimension of $\tau_k(X)$ is obtained by the isomorphism.


\end{proof}

\begin{remark}
The last statement of Proposition~\ref{prop:tau-sigma}, $\Sigma_n^{(n-1)}\simeq\Sigma_n$, is the \((n-1)\)-self-duality of the Segre embedding
\((\Pj^1)^{\times n}\), which also follows from the general theory of higher-order selfdual toric varieties \cite{dickenstein2014higher} and \cite[Theorem~5.14]{dickenstein2017higher}.
\end{remark}

For notational convenience, we extend the higher-dual filtration by setting  $\Sigma_n^{(0)}:=\Pj(\Vn^\vee)$.  Moreover, since \(T_x^n\Sigma_n=\Pj(\Vn)\) for every \(x\in\Sigma_n\), one has $\Sigma_n^{(n)}=\varnothing$.  At the primal endpoint, Lemma~\ref{lem:orthogonal-osculating} implies $\tau_{n-1}(\Sigma_n)=\Pj(\Vn)$. Finally, we adopt the formal convention  $\tau_{-1}(\Sigma_n):=\varnothing$.

With these conventions, Proposition~\ref{prop:tau-sigma} extends to
\[
\tau_k(\Sigma_n)
\simeq
\Sigma_n^{(n-k-1)},
\qquad
0\leq k\leq n-1.
\]

We therefore obtain two equivalent filtrations:
\[
\begin{array}{ccccc}
\Sigma_n
&\subset&
\tau_1(\Sigma_n)
&\subset\cdots\subset&
\tau_{n-2}(\Sigma_n)
\subset
\Pj(\Vn)
\\[1mm]
\rotatebox{90}{$\simeq$}
&&
\rotatebox{90}{$\simeq$}
&&
\rotatebox{90}{$\simeq$}
\\[-1mm]
\Sigma_n^{(n-1)}
&\subset&
\Sigma_n^{(n-2)}
&\subset\cdots\subset&
\Sigma_n^{(1)}
\subset
\Sigma_n^{(0)}.
\end{array}
\]
Under the identification
\(\Pj(\Vn)\simeq\Pj(\Vn^\vee)\), these two filtrations are the same filtration read in opposite orders.

This observation motivates our main definition.

\begin{definition}[Osculatory depth]
\label{def:osculatory-depth}
Let \(0\neq\psi\in\Vn\). The \emph{osculatory depth} of \(\psi\) with respect to \(\Sigma_n\) is the unique integer
\[
\mu(\psi)\in\{0,\ldots,n-1\}
\]
characterized by either of the following equivalent conditions,
\begin{enumerate}
    \item
    \[
    [\psi^\flat]\in\Sigma_n^{(\mu(\psi))}
    \setminus
    \Sigma_n^{(\mu(\psi)+1)},
    \]
    where by convention
    \(\Sigma_n^{(0)}=\Pj(\Vn^\vee)\), or

    \item
    \[
    [\psi]\in
    \tau_{n-\mu(\psi)-1}(\Sigma_n)
    \setminus
    \tau_{n-\mu(\psi)-2}(\Sigma_n).
    \]
   
\end{enumerate}
\end{definition}

Thus states whose associated dual point lies outside the hyperdeterminant hypersurface have osculatory depth \(0\), whereas fully separable states have maximal osculatory depth \(n-1\).

\begin{proposition}\label{prop:SLOCCdepth}
The osculatory depth is invariant under SLOCC transformations. More precisely, for every
\[
g\in G=\operatorname{SL}_2(\C)^{\times n}
\]
and every nonzero \(\psi\in\Vn\),
\[
\mu(g\psi)=\mu(\psi).
\]
\end{proposition}

\begin{proof}
Each osculating variety \(\tau_k(\Sigma_n)\) is \(G\)-invariant, since \(\Sigma_n\) is \(G\)-homogeneous and the construction of osculating spaces is equivariant. Equivalently, the higher dual varieties \(\Sigma_n^{(k)}\) are \(G\)-invariant under the dual action. The result follows immediately from Definition~\ref{def:osculatory-depth}.
\end{proof}

\subsection{The three-qubit case}

\begin{example}[Three qubits]\label{ex:3qubit1}
Let
\[
\Sigma_3
=
\Pj^1\times\Pj^1\times\Pj^1
\subset\Pj^7.
\]
For three qubits, the tangential variety coincides, under the equivariant self-duality, with the ordinary dual variety \cite{holweck2012geometric}:
\[
\tau(\Sigma_3)
\simeq
\Sigma_3^\vee.
\]
The latter is the quartic hypersurface defined by Cayley's
\(2\times2\times2\) hyperdeterminant. Consequently,
\[
\Sigma_3
\subset
\tau(\Sigma_3)
\subset
\Pj^7
\]
is the osculating filtration, while the corresponding higher-dual filtration is
\[
\Sigma_3^{(2)}
\simeq
\Sigma_3
\subset
\Sigma_3^{(1)}
=
\Sigma_3^\vee
\subset
\Sigma_3^{(0)}
=
\Pj(\V_3^\vee).
\]

Recall the six SLOCC orbit types of three-qubit states \cite{dur2000three,holweck2012geometric}. We may choose the following representatives:
\[
\begin{aligned}
S&=e_\varnothing,\\
B_1&=e_\varnothing+e_{23},\\
B_2&=e_\varnothing+e_{13},\\
B_3&=e_\varnothing+e_{12},\\
W_3&=e_1+e_2+e_3,\\
GHZ_3&=e_\varnothing+e_{123}.
\end{aligned}
\]
The GHZ orbit is the open orbit in projective three-qubit space and is characterized by a nonzero hyperdeterminant, while the \(W\), biseparable, and separable orbit types lie on the hyperdeterminant hypersurface. Moreover, only the separable orbit lies in \(\Sigma_3\). The corresponding osculatory depths are therefore

\begin{table}[ht]
\centering
\begin{tabular}{c|c}
\hline
SLOCC type & Osculatory depth \(\mu\)\\
\hline
\(S\) & \(2\)\\
\(B_i\), \(i=1,2,3\) & \(1\)\\
\(W_3\) & \(1\)\\
\(GHZ_3\) & \(0\)\\
\hline
\end{tabular}
\caption{Osculatory depth of the three-qubit SLOCC orbit types.}
\label{tab:depth-three-qubits}
\end{table}

Thus the osculatory depth already distinguishes the GHZ, non-GHZ entangled/biseparable, and fully separable strata. It does not, however, distinguish the \(W\) orbit from the three biseparable orbit types. This motivates the finer invariant based on contact loci introduced in the next section.
\end{example}

\section{Contact Loci}
\label{sec:contact}

The higher dual varieties introduced in the previous section record the existence of hyperplanes having higher-order contact with the Segre variety. They do not, however, record where this contact occurs. In this section, we refine the osculatory-depth invariant by considering the full locus of points at which a given hyperplane has a prescribed order of contact with \(\Sigma_n\). Recall that, for $[\varphi]\in\Pj(\Vn^\vee)$,
we denote by $s_\varphi=\Sigma_n\cap H_\varphi$ 
the corresponding hyperplane section of the Segre variety. For a state
\(\psi\in\Vn\), we use the notation $s_\psi:=s_{\psi^\flat}$.

\subsection{Contact loci}

\begin{definition}[Contact locus]
\label{def:contact-locus}
Let $0\neq\varphi\in\Vn^\vee$
and let \(q\geq1\). The \emph{contact locus of order at least \(q\)} associated with \(\varphi\) is
\[
C_q(\varphi)
:=
\left\{
p\in\Sigma_n
\;\middle|\;
\operatorname{mult}_p(s_\varphi)\geq q
\right\}.
\]
For a nonzero state \(\psi\in\Vn\), we set
\[
C_q(\psi):=C_q(\psi^\flat).
\]
\end{definition}

Here \(\operatorname{mult}_p(s_\varphi)\) denotes the order of vanishing at \(p\) of a local equation defining the hyperplane section \(s_\varphi\). More precisely, if \(f_\varphi\) is such a local equation in coordinates centered at \(p\), then
\[
\operatorname{mult}_p(s_\varphi)
=
\min
\left\{
|\alpha|
\;\middle|\;
\partial^\alpha f_\varphi(p)\neq0
\right\}.
\]
This multiplicity is independent of the
choice of local coordinates and of the
local trivialization of
$\mathcal O(1,\ldots,1)$.
Indeed, two local trivializations differ
by multiplication by an invertible regular
function, which does not change the order
of vanishing.
The relation with the higher dual varieties is immediate.

\begin{proposition}
\label{prop:contact-higher-dual}
Let \(q\geq1\). For $0\neq\varphi\in\Vn^\vee$ and \(p\in\Sigma_n\), we have the following equivalent conditions:
\[
p\in C_q(\varphi) \Leftrightarrow
\operatorname{mult}_p(s_\varphi)\geq q
\Leftrightarrow
T_p^{q-1}\Sigma_n\subset H_\varphi.
\]
Consequently,
\[
C_q(\varphi)\neq\varnothing
\quad\Longleftrightarrow\quad
[\varphi]\in\Sigma_n^{(q-1)},
\]
where, as in the previous section, we use the convention
$\Sigma_n^{(0)}=\Pj(\Vn^\vee).$
\end{proposition}

\begin{proof}
Choose local coordinates centered at \(p\) and a local affine lift $\widehat{x}(t)$ of the Segre embedding. The hyperplane section is locally defined by
\[
f_\varphi(t)
=
\varphi\bigl(\widehat{x}(t)\bigr).
\]
The condition
\[
\operatorname{mult}_p(s_\varphi)\geq q
\]
means precisely that all derivatives of \(f_\varphi\) of order at most
\(q-1\) vanish at the origin. Equivalently,
\[
\varphi
\left(
\frac{\partial^{|\alpha|}\widehat{x}}
{\partial t^\alpha}(0)
\right)
=0
\qquad
\text{for all }|\alpha|\leq q-1.
\]
By Definition~\ref{def:osculating-space}, this is equivalent to
\[
T_p^{q-1}\Sigma_n\subset H_\varphi.
\]
The last assertion follows from the definition of the higher dual variety.
\end{proof}

Thus, while membership in $\Sigma_n^{(q-1)}$ records only the existence of a point of contact of order at least \(q\), the variety \(C_q(\varphi)\) records the complete locus of such points. Its dimension, degree, number of irreducible components, and more generally its geometry can therefore provide information not captured by the higher-dual filtration alone.

For a state of osculatory depth \(\mu(\psi)\), the most relevant contact locus is the one corresponding to its maximal order of contact.

\begin{definition}[Maximal contact locus]
\label{def:maximal-contact-locus}
Let \(0\neq\psi\in\Vn\). We define the \emph{maximal contact locus} of \(\psi\) by
\[
C(\psi)
:=
C_{\mu(\psi)+1}(\psi).
\]
By definition of the osculatory depth, $C_{\mu(\psi)+1}(\psi)\neq\varnothing, C_{\mu(\psi)+2}(\psi)=\varnothing$.
\end{definition}

The contact loci behave naturally under the SLOCC action.

\begin{proposition}[SLOCC invariance of contact loci]
\label{prop:slocc-invariance-contact-loci}
For every $g\in G=\operatorname{SL}_2(\C)^{\times n}$,

every nonzero state \(\psi\in\Vn\), and every \(q\geq1\),
\[
C_q(g\psi)
=
g\bigl(C_q(\psi)\bigr).
\]
In particular,
\[
C(g\psi)=g\bigl(C(\psi)\bigr).
\]
Consequently, the isomorphism class of \(C_q(\psi)\), and in particular the quantities
\[
\dim C_q(\psi), \deg C_q(\psi), 
\#\operatorname{Irr}\bigl(C_q(\psi)\bigr),
\]
are SLOCC invariants.
\end{proposition}

\begin{proof}
Since the identification $\flat:\Vn\longrightarrow\Vn^\vee$  is \(G\)-equivariant,
\[
(g\psi)^\flat
=
g\cdot\psi^\flat.
\]
Therefore the corresponding hyperplane sections satisfy
\[
s_{g\psi}
=
g(s_\psi).
\]
The action of \(g\) is an algebraic automorphism of \(\Sigma_n\), and hence preserves local multiplicities. Thus
\[
\operatorname{mult}_{gp}(s_{g\psi})
=
\operatorname{mult}_{p}(s_\psi).
\]
It follows that
\[
p\in C_q(\psi)
\Leftrightarrow
gp\in C_q(g\psi),
\]
which proves
\[
C_q(g\psi)=g\bigl(C_q(\psi)\bigr).
\]
The remaining statements follow because projective automorphisms preserve dimension, degree, and irreducible decomposition.
\end{proof}

\subsection{Jet matrices and equations for contact loci}

To compute the contact loci explicitly, it is convenient to write the hyperplane sections in local coordinates.

Recall that the Segre embedding is given in homogeneous coordinates by
\[
x_I
=
\prod_{i\in I}v_i
\prod_{i\notin I}u_i,
\qquad
I\subset[n].
\]
Consider the standard affine chart $U_\varnothing
=
\{u_1\neq0,\ldots,u_n\neq0\}
\simeq\C^n$ 
and introduce the affine coordinates
\[
z_i:=\frac{v_i}{u_i},
\qquad
z_I:=\prod_{i\in I}z_i.
\]
An affine lift of the Segre embedding is then
\[
\widehat{\operatorname{Seg}}_n(z)
=
\sum_{I\subset[n]}z_Ie_I.
\]

Let
\[
\varphi
=
\sum_{I\subset[n]}a_Ie_I^\vee
\in\Vn^\vee.
\]
On \(U_\varnothing\), the corresponding hyperplane section is locally defined by the multiaffine polynomial
\[
f_\varphi(z_1,\ldots,z_n)
=
\varphi\bigl(\widehat{\operatorname{Seg}}_n(z)\bigr)
=
\sum_{I\subset[n]}a_Iz_I.
\]
\begin{remark}[Relation with matroid-supported states]\label{rem:matroid-supported-states} 
A matroid-supported state, in the sense of \cite{huang2026quantum}, is a multipartite quantum state whose support, i.e. the computational basis states with nonzero amplitude, is the set of basis of a matroid.
For a state \[ \psi=\sum_{I\subset[n]}a_Ie_I, \] the multiaffine generating polynomial considered in \cite{huang2026quantum} is \[ g_\psi(z)=\sum_{I\subset[n]}a_Iz_I. \] In our setting, the symplectic identification \[ e_I^\flat=(-1)^{|I|}e_{I^c}^\vee \] gives \[ f_{\psi^\flat}(z) = \sum_{I\subset[n]}(-1)^{|I|}a_Iz_{I^c}. \] Equivalently, on the algebraic torus \((\C^\ast)^n\subset U_\varnothing\), \[ f_{\psi^\flat}(z) = z_1\cdots z_n\, g_\psi\left(-z_1^{-1},\ldots,-z_n^{-1}\right). \] Consequently, if \(\psi\) is supported on the bases of a rank-\(r\) matroid \(M\), then \(f_{\psi^\flat}\) is, up to the scalar \((-1)^r\), supported on the bases of the dual matroid \(M^\ast\). While the factorization of \(g_\psi\) is used in \cite{huang2026quantum} to study tensor-product decompositions, we use the local vanishing properties of \(f_{\psi^\flat}\) to study contact loci and osculatory depth. \end{remark}

Since \(f_\varphi\) has degree at most one in each variable, every derivative involving the same variable more than once vanishes. The nonzero derivatives are therefore naturally indexed by subsets of \([n]\), rather than by arbitrary multi-indices.

For $J\subset[n]$,
we set
$\partial_J
:=
\prod_{j\in J}
\dfrac{\partial}{\partial z_j}$,
with the convention $\partial_\varnothing=\operatorname{Id}$.

\begin{definition}[Reduced jet matrix]
\label{def:qubit-reduced-jet-matrix}
For \(0\leq k\leq n\), the \emph{reduced \(k\)-jet matrix} of the Segre parametrization is
\[
A^{(k)}(z)
=
\left(
\partial_Jz_I
\right)_{
\substack{|J|\leq k\\ I\subset[n]}
}.
\]
The rows are indexed by subsets \(J\subset[n]\) satisfying
\[
|J|\leq k,
\]
while the columns are indexed by all subsets \(I\subset[n]\).
\end{definition}

Its entries have the simple closed form
\[
A^{(k)}(z)_{J,I}
=
\begin{cases}
z_{I\setminus J},& J\subseteq I,\\
0,& J\not\subseteq I.
\end{cases}
\]

\begin{proposition}[Rank of the reduced jet matrix]
\label{prop:qubit-jet-matrix-rank}
For every $z\in\C^n$
and every \(0\leq k\leq n\),
\[
\rank A^{(k)}(z)
=
\sum_{j=0}^{k}\binom nj.
\]
Consequently,
\[
\dim\Ker A^{(k)}(z)
=
\sum_{j=k+1}^{n}\binom nj.
\]
\end{proposition}

\begin{proof}
Consider the square submatrix whose rows and columns are both indexed by subsets of \([n]\) of cardinality at most \(k\). Order these subsets by any total order refining inclusion.

The entry indexed by \((J,I)\) vanishes unless $J\subseteq I$, while for \(J=I\) it is equal to \(1\). The resulting square matrix is therefore triangular with diagonal entries equal to \(1\). Hence it has full rank $\displaystyle \sum_{j=0}^k\binom nj$.

Since this is also the total number of rows of \(A^{(k)}(z)\), the first assertion follows. The second is obtained by subtracting this rank from the number \(2^n\) of columns.
\end{proof}

The contact loci can now be obtained directly from these matrices.

\begin{proposition}[Jet equations for contact loci]
\label{prop:contact-jet-equations}
Let $\varphi
=
\sum_{I\subset[n]}a_Ie_I^\vee$, and 
$a=(a_I)_{I\subset[n]}$.

Then, on the affine chart \(U_\varnothing\simeq\C^n\),
\[
C_q(\varphi)\cap U_\varnothing
=
\left\{
z\in\C^n
\;\middle|\;
A^{(q-1)}(z)a=0
\right\}.
\]
More generally, on the same chart, the \(k\)-th osculatory incidence relation is described by
\[
A^{(k)}(z)a=0.
\]
\end{proposition}

\begin{proof}
By definition, $z\in C_q(\varphi)$ if and only if $\partial_Jf_\varphi(z)=0 \text{ for every }|J|\leq q-1$.

Since
\[
\partial_Jf_\varphi(z)
=
\sum_{I\subset[n]}
a_I\,\partial_Jz_I,
\]
these equations are precisely
\[
A^{(q-1)}(z)a=0.
\]
The statement concerning the osculatory incidence relation follows in the same way.
\end{proof}

Thus the computation of \(C_q(\varphi)\) reduces, on each standard affine chart of \((\Pj^1)^n\), to solving an explicit polynomial system obtained from the reduced jet matrix. This will form the basis of the algorithm described in Subsection~\ref{subsec:algorithm}.

\subsection{The three-qubit case}

We illustrate the computation of the contact loci in the three-qubit case. Recall from the previous section that
\[
\Sigma_3
\simeq
\Sigma_3^{(2)}
\subset
\tau(\Sigma_3)
\simeq
\Sigma_3^{(1)}
\subset
\Pj^7.
\]

On the affine chart \(U_\varnothing\), order the columns according to
\[
\varnothing,\,
1,\,
2,\,
3,\,
12,\,
13,\,
23,\,
123.
\]
The reduced jet matrix of order one is
\[
A^{(1)}(z)
=
\begin{pmatrix}
1&z_1&z_2&z_3&z_1z_2&z_1z_3&z_2z_3&z_1z_2z_3\\
0&1&0&0&z_2&z_3&0&z_2z_3\\
0&0&1&0&z_1&0&z_3&z_1z_3\\
0&0&0&1&0&z_1&z_2&z_1z_2
\end{pmatrix}.
\]
The second reduced jet matrix is obtained by adding the rows indexed by
\(12,13,23\):
\[
A^{(2)}(z)
=
\left(
\begin{array}{c}
A^{(1)}(z)\\[1mm]
\hline
0\;0\;0\;0\;1\;0\;0\;z_3\\
0\;0\;0\;0\;0\;1\;0\;z_2\\
0\;0\;0\;0\;0\;0\;1\;z_1
\end{array}
\right).
\]

We now determine the maximal contact loci of the six three-qubit SLOCC orbit types.

Consider a representative of the separable states, $S=e_\varnothing$. Since $S^\flat=e_{123}^\vee$, 
the associated hyperplane section is
\[
s_S:
x_{123}
=
v_1v_2v_3
=
0.
\]
At the point $
[e_\varnothing]
=
([1:0],[1:0],[1:0]),
$ its local equation is $z_1z_2z_3=0$, which vanishes to order \(3\). Hence
\[ C_3(S) = \{[e_\varnothing]\}. \]

Let $B_1=e_\varnothing+e_{23}$ be a representative of the first biseparable orbit.
We now have
\[
s_{B_1}: x_{123}+x_1=0.
\]
Equivalently,
\[
v_1v_2v_3+v_1u_2u_3
=
v_1(v_2v_3+u_2u_3)
=
0.
\]

The product \(v_1(v_2v_3+u_2u_3)\) has multiplicity \(2\) precisely where both factors vanish. Therefore
\[
C_2(B_1)
=
\left\{
v_1=0,\;
u_2u_3+v_2v_3=0
\right\} \simeq\Pj^1.
\]

The cases \(B_2\) and \(B_3\) are obtained by permuting the three qubit factors.

We now consider the $W_3$ state, $W_3=e_1+e_2+e_3$. Up to multiplication by a nonzero scalar,
\[
s_{W_3}: x_{12}+x_{13}+x_{23}=0,
\]
that is,
\[
v_1v_2u_3
+
v_1u_2v_3
+
u_1v_2v_3
=
0.
\]
On the affine chart \(U_\varnothing\), its local equation is $z_1z_2+z_1z_3+z_2z_3=0$.
The equations for a point of multiplicity at least \(2\) are
\[
z_1z_2+z_1z_3+z_2z_3=0, z_2+z_3=0, z_1+z_3=0, z_1+z_2=0.
\]
They imply
\[
z_1=z_2=z_3=0.
\]
The same jet computation on the remaining seven standard affine charts gives the unit ideal. Hence no additional point of multiplicity at least two occurs outside \(U_\varnothing\), and \[ C_2(W_3)=\{[e_\varnothing]\}. \]

Finally, let us consider $GHZ_3=e_\varnothing+e_{123}$. The associated hyperplane section is
\[
s_{GHZ_3}:
x_{123}-x_\varnothing=0,
\]
or equivalently
\[
v_1v_2v_3-u_1u_2u_3=0.
\]

This hyperplane section is smooth. Indeed, \[ [GHZ_3^\flat]\notin\Sigma_3^{(1)}, \] and Proposition~\ref{prop:contact-higher-dual} therefore gives \[ C_2(GHZ_3)=\varnothing. \]

Its maximal contact locus is therefore simply its hyperplane section:
\[
C(GHZ_3)
=
C_1(GHZ_3)
=
\left\{
v_1v_2v_3-u_1u_2u_3=0
\right\}
\subset
(\Pj^1)^3.
\]

We can summarize the three-qubit case as follows:
\[
\begin{array}{c|c|c}
\text{SLOCC type}
&
\mu
&
C(\psi)=C_{\mu+1}(\psi)
\\
\hline
S
&
2
&
\text{one point}
\\
B_i
&
1
&
\Pj^1
\\
W_3
&
1
&
\text{one point}
\\
GHZ_3
&
0
&
\{v_1v_2v_3-u_1u_2u_3=0\}
\end{array}
\]

This illustrates how contact loci refine the stratification obtained from the osculatory depth alone.

\section{Standard Families and Asymptotic Behavior}
\label{sec:asymptotic}

In this section, we compute the osculatory depth and contact loci for several families of \(n\)-qubit states. We first consider separable, \(W\), and \(GHZ\) states, and then turn to the more general family of Dicke states. These examples provide closed formulas valid for arbitrary \(n\) and illustrate the asymptotic behavior of the invariants introduced in the previous sections.

Recall that the osculatory depth \(\mu(\psi)\) is related to the maximal contact multiplicity by
\begin{equation}
\label{eq:depth-max-multiplicity}
\mu(\psi)+1
=
\max_{p\in\Sigma_n}\operatorname{mult}_p(s_\psi).
\end{equation}
Equivalently, the maximal contact locus of \(\psi\) is
\(C(\psi)=C_{\mu(\psi)+1}(\psi)\).

For later use, we introduce the multihomogeneous elementary symmetric forms
\begin{equation}
\label{eq:elementary-multihomogeneous}
E_r^{(n)}
:=
\sum_{\substack{J\subseteq[n]\\ |J|=r}}
\prod_{j\in J}v_j
\prod_{j\notin J}u_j,
\qquad
0\leq r\leq n,
\end{equation}
and set \(M_0:=u_1\cdots u_n\) and \(M_1:=v_1\cdots v_n\).

\subsection{Separable states}
\label{subsec:separable-states}

Maximal osculatory depth characterizes the separable locus. Indeed, Definition~\ref{def:osculatory-depth} and Proposition~\ref{prop:tau-sigma} imply
\[
[\psi]\in\Sigma_n
\quad\Longleftrightarrow\quad
\mu(\psi)=n-1.
\]
Although the depth alone therefore detects separability, it is useful to describe all contact loci explicitly.

\begin{theorem}[Separable states]
\label{thm:qubit-separable-states}
Let
\[
\psi=w_1\otimes\cdots\otimes w_n,
\qquad
w_i=\alpha_i e_0^{(i)}+\beta_i e_1^{(i)},
\]
be a nonzero separable state. Define the linear form
\[
L_i(u_i,v_i):=\alpha_i v_i-\beta_i u_i
\]
on the \(i\)-th factor. Then the hyperplane section \(s_\psi\) is defined, up to a nonzero scalar, by
\(L_1\cdots L_n=0\).

For every \(1\leq q\leq n\),
\begin{equation}
\label{eq:separable-contact}
C_q(\psi)
=
\bigcup_{\substack{S\subseteq[n]\\ |S|=q}}
\{L_i=0\text{ for every }i\in S\}.
\end{equation}
In particular, \(\mu(\psi)=n-1\) and \(C_n(\psi)=\{[\psi]\}\).
\end{theorem}

\begin{proof}
By the \(G\)-equivariant identification introduced in Section~\ref{subsec:notation}, one has
\(w_i^\flat=\alpha_i(e_1^{(i)})^\vee-\beta_i(e_0^{(i)})^\vee\).
Hence a defining equation for \(s_\psi\) is \(L_1\cdots L_n\).

At a point \(p\in(\Pj^1)^n\), each \(L_i\) either vanishes simply or does not vanish. Therefore
\[
\operatorname{mult}_p(s_\psi)
=
\#\{i\in[n]\mid L_i(p)=0\}.
\]
The condition \(\operatorname{mult}_p(s_\psi)\geq q\) is thus equivalent to the simultaneous vanishing of at least \(q\) of the forms \(L_i\), which gives~\eqref{eq:separable-contact}.

For a subset \(S\subseteq[n]\) of cardinality \(q\), the equations \(L_i=0\), \(i\in S\), fix one point in each of the corresponding factors, while the other factors remain free. Hence every irreducible component is naturally isomorphic to \((\Pj^1)^{n-q}\). For \(q=n\), all factors are fixed and the resulting point is precisely \([\psi]\).
\end{proof}

Thus \(C_q(\psi)\) has exactly \(\binom nq\) irreducible components, each isomorphic to \((\Pj^1)^{n-q}\). Their pairwise and higher intersections form the deeper contact strata \(C_{q+1}(\psi)\), \(C_{q+2}(\psi)\), and so forth.

\subsection{\(W\)-states}
\label{subsubsec:qubit-w-states}

Consider the \(n\)-qubit \(W\)-state
\[
W_n:=\sum_{|I|=1}e_I.
\]
Since \(e_I^\flat=(-1)^{|I|}e_{I^c}^\vee\), the associated hyperplane section is defined, up to a nonzero scalar, by \(E_{n-1}^{(n)}=0\).

\begin{theorem}[\(W\)-states]
\label{thm:qubit-w-states}
For \(n\geq2\),
\begin{equation}
\label{eq:w-depth}
\mu(W_n)=n-2.
\end{equation}
Moreover, for every \(q\geq2\),
\begin{equation}
\label{eq:w-contact-loci}
C_q(W_n)
=
\bigcup_{\substack{B\subseteq[n]\\ |B|=q+1}}
\{v_i=0\text{ for every }i\in B\}.
\end{equation}
Consequently, for \(n\geq3\), the maximal contact locus
\(C(W_n)=C_{n-1}(W_n)\) consists of the single torus-fixed point
\[
p_\varnothing
=
([1:0],\ldots,[1:0]).
\]
\end{theorem}

\begin{proof} Let \(p=([u_i:v_i])_{i=1}^n\in(\Pj^1)^n\), and set \[ A(p):=\{i\mid u_i(p)=0\}, \qquad B(p):=\{i\mid v_i(p)=0\}. \] The sets \(A(p)\) and \(B(p)\) are disjoint. Each monomial of \(E_{n-1}^{(n)}\) contains exactly one factor \(u_\ell\) and the factors \(v_i\) for \(i\neq\ell\). Its order of vanishing at \(p\) is therefore \[ |B(p)\setminus\{\ell\}| + \begin{cases} 1,&\ell\in A(p),\\ 0,&\ell\notin A(p). \end{cases} \] Assume first that \(B(p)\neq\varnothing\). The minimum over \(\ell\) is \(|B(p)|-1\), obtained precisely when \(\ell\in B(p)\). Moreover, in local coordinates centered at \(p\), the lowest-degree term corresponding to \(\ell\in B(p)\) is a nonzero scalar multiple of \[ \prod_{i\in B(p)\setminus\{\ell\}}z_i. \] These monomials are distinct for distinct values of \(\ell\), so they cannot cancel. Consequently, \[ \operatorname{mult}_p(s_{W_n}) = |B(p)|-1 \qquad \text{if }B(p)\neq\varnothing. \] Assume now that \(B(p)=\varnothing\). Then all \(v_i(p)\) are nonzero. After trivializing by \(v_1\cdots v_n\), the section is locally defined by \[ \sum_{\ell=1}^n\frac{u_\ell}{v_\ell}. \] This is an affine-linear function in local coordinates on the corresponding product chart, and therefore its multiplicity at \(p\) is at most one. Hence no point satisfying \(B(p)=\varnothing\) belongs to \(C_q(W_n)\) for \(q\geq2\). It follows that, for every \(q\geq2\), \[ \operatorname{mult}_p(s_{W_n})\geq q \quad\Longleftrightarrow\quad |B(p)|\geq q+1. \] Equivalently, \[ C_q(W_n) = \bigcup_{\substack{B\subseteq[n]\\ |B|=q+1}} \{v_i=0\text{ for every }i\in B\}, \] which proves~\eqref{eq:w-contact-loci}. The largest possible multiplicity is \(n-1\), attained at \[ p_\varnothing = ([1:0],\ldots,[1:0]), \] for which \(B(p_\varnothing)=[n]\). Thus \[ \max_{p\in\Sigma_n}\operatorname{mult}_p(s_{W_n})=n-1. \] Equation~\eqref{eq:depth-max-multiplicity} then gives \[ \mu(W_n)=n-2. \] Finally, if \(n\geq3\), then \[ C(W_n)=C_{n-1}(W_n) = \{p_\varnothing\}. \] \end{proof}

\begin{remark}[Geometry of the \(W_n\) contact loci]
\label{rem:geometry-contact-w}
For a fixed subset \(B\subseteq[n]\) with \(|B|=q+1\), the equations \(v_i=0\), \(i\in B\), fix \(q+1\) factors at \([1:0]\), while the remaining \(n-q-1\) factors are free. Hence every component is isomorphic to \((\Pj^1)^{n-q-1}\), and \(C_q(W_n)\) is a union of \(\binom n{q+1}\) such sub-Segre varieties.

For example, when $n\geq 4$, \(C_{n-2}(W_n)\) is a union of \(n\) copies of \(\Pj^1\), whereas \(C_{n-1}(W_n)=\{p_\varnothing\}\) for \(n\geq3\).
\end{remark}

\subsection{\(GHZ\)-states}
\label{subsubsec:qubit-ghz-states}

Let
\[
GHZ_n:=e_\varnothing+e_{[n]}.
\]
Its associated hyperplane section is defined, up to a nonzero scalar, by
\[
M_1+(-1)^nM_0=0.
\]

\begin{theorem}[\(GHZ\)-states]
\label{thm:qubit-ghz-states}
For \(n\geq2\),
\begin{equation}
\label{eq:ghz-depth}
\mu(GHZ_n)
=
\left\lfloor\frac n2\right\rfloor-1.
\end{equation}
For \(q\geq2\),
\begin{equation}
\label{eq:ghz-contact}
C_q(GHZ_n)
=
\bigcup_{\substack{
A,B\subseteq[n]\\
A\cap B=\varnothing\\
|A|=|B|=q}}
Z_{A,B},
\end{equation}
where
\[
Z_{A,B}
:=
\{u_i=0\text{ for }i\in A,\;
v_j=0\text{ for }j\in B\}.
\]
In particular, \(C_q(GHZ_n)\neq\varnothing\) if and only if \(2q\leq n\).
\end{theorem}

\begin{proof}
For \(p\in(\Pj^1)^n\), set again
\(A(p)=\{i\mid u_i(p)=0\}\) and \(B(p)=\{i\mid v_i(p)=0\}\).
The two sets are disjoint.

The monomial \(M_0\) vanishes at \(p\) to order \(|A(p)|\), while \(M_1\) vanishes to order \(|B(p)|\). If these orders are different, the smaller one gives the multiplicity. If they are equal and positive, their initial terms involve disjoint sets of local variables and therefore cannot cancel.

For \(q\geq2\), it follows that
\[
\operatorname{mult}_p(s_{GHZ_n})\geq q
\quad\Longleftrightarrow\quad
|A(p)|\geq q
\text{ and }
|B(p)|\geq q.
\]
This proves~\eqref{eq:ghz-contact}. Such disjoint subsets exist exactly when \(2q\leq n\), so the maximal multiplicity is \(\lfloor n/2\rfloor\). Equation~\eqref{eq:depth-max-multiplicity} gives~\eqref{eq:ghz-depth}.\\
For $n=2,3$, the associated hyperplane
section is nonempty and smooth.
Consequently, its maximal multiplicity
is one, in agreement with the stated
formula.
\end{proof}

\begin{remark}[Geometry of the \(GHZ_n\) contact loci]
\label{rem:geometry-contact-ghz}
For fixed disjoint subsets \(A,B\subseteq[n]\) with \(|A|=|B|=q\), the variety \(Z_{A,B}\) is isomorphic to \((\Pj^1)^{n-2q}\). Hence, whenever \(q\geq2\) and \(2q\leq n\), \(C_q(GHZ_n)\) is a union of
\[
\frac{n!}{q!\,q!\,(n-2q)!}
\]
sub-Segre varieties of dimension \(n-2q\).

If \(n=2r\geq4\), the maximal contact locus \(C_r(GHZ_n)\) consists of
\[
\frac{(2r)!}{r!\,r!}
\]
torus-fixed points. If \(n=2r+1\geq5\), the maximal contact locus \(C_r(GHZ_n)\) is a union of
\[
\frac{(2r+1)!}{r!\,r!}
\]
copies of \(\Pj^1\).

The three-qubit case is exceptional in this description because its maximal contact order is \(1\): as seen previously, \(C(GHZ_3)=C_1(GHZ_3)\) is the smooth hyperplane section defined by \(v_1v_2v_3-u_1u_2u_3=0\).
\end{remark}

\subsection{Dicke states}
\label{subsubsec:qubit-dicke-states}

For \(0\leq m\leq n\), the \(m\)-excitation Dicke state is
\[
D_m^n
:=
\sum_{\substack{I\subseteq[n]\\ |I|=m}}e_I.
\]

Set \(r:=n-m\). By the \(G\)-equivariant identification introduced in Section~\ref{subsec:notation}, every summand \(e_I\), \(|I|=m\), is sent to
\((-1)^m e_{I^c}^\vee\). Thus the hyperplane section associated with \(D_m^n\) is defined, up to the common nonzero scalar \((-1)^m\), by
\begin{equation}
\label{eq:dicke-associated-section}
E_r^{(n)}
=
\sum_{\substack{J\subseteq[n]\\ |J|=r}}
\prod_{j\in J}v_j
\prod_{j\notin J}u_j.
\end{equation}


The main point is that the maximal multiplicity can be detected at the torus-fixed points of \((\Pj^1)^n\). To make this precise, let us introduce the natural torus action on the Segre variety. Let
\[
T=(\C^\ast)^n
\]
act on \(\Sigma_n=(\Pj^1)^n\) by
\[
(t_1,\ldots,t_n)\cdot
\bigl([u_1:v_1],\ldots,[u_n:v_n]\bigr)
=
\bigl([u_1:t_1v_1],\ldots,[u_n:t_nv_n]\bigr).
\]
The fixed points of this action are precisely the \(2^n\) points obtained by choosing, in each factor, either \([1:0]\) or \([0:1]\).

For every subset \(A\subseteq[n]\), we denote by \(p_A\) the torus-fixed point defined by
\[
[u_i:v_i](p_A)
=
\begin{cases}
[0:1],& i\in A,\\
[1:0],& i\notin A.
\end{cases}
\]
In particular,
\[
p_\varnothing=([1:0],\ldots,[1:0]),
\qquad
p_{[n]}=([0:1],\ldots,[0:1]).
\]

To study the contact loci of Dicke states, we consider the diagonal one-parameter subgroup
\[
\mathbb G_m\longrightarrow T,
\qquad
t\longmapsto(t,\ldots,t),
\]
which acts on \(\Sigma_n\) by
\[
t\cdot
\bigl([u_1:v_1],\ldots,[u_n:v_n]\bigr)
=
\bigl([u_1:t v_1],\ldots,[u_n:t v_n]\bigr).
\]

\begin{lemma}[Semi-invariance of the Dicke section]
\label{lem:dicke-semi-invariance}
Under the diagonal one-parameter action introduced above, one has
\[
E_r^{(n)}(t\cdot p)=t^rE_r^{(n)}(p).
\]
Consequently, every contact locus \(C_q(D_m^n)\) is stable under this action.
\end{lemma}

\begin{proof}
Every monomial in \(E_r^{(n)}\) contains exactly \(r\) of the variables \(v_i\). Replacing each \(v_i\) by \(t v_i\) therefore multiplies the defining equation by \(t^r\).

For fixed \(t\neq0\), the action is an automorphism of \((\Pj^1)^n\), and multiplication of a local equation by the nonzero scalar \(t^r\) does not change its order of vanishing. Hence
\[
\operatorname{mult}_{t\cdot p}(s_{D_m^n})
=
\operatorname{mult}_{p}(s_{D_m^n}),
\]
so each \(C_q(D_m^n)\) is invariant.
\end{proof}

\begin{proposition}[Localization of Dicke contacts]
\label{prop:dicke-toric-localization}
If \(C_q(D_m^n)\neq\varnothing\), then \(C_q(D_m^n)\) contains a torus-fixed point of \((\Pj^1)^n\).

More precisely, let \(p=([u_i:v_i])_{i=1}^n\in C_q(D_m^n)\) and set
\(A(p):=\{i\in[n]\mid u_i(p)=0\}\). Then
\[
p_{A(p)}
:=
\lim_{t\to0}t\cdot p
\]
belongs to \(C_q(D_m^n)\), where
\[
[u_i:v_i](p_{A(p)})
=
\begin{cases}
[0:1],&i\in A(p),\\
[1:0],&i\notin A(p).
\end{cases}
\]
In particular, the maximal contact locus
\(C_{\mu(D_m^n)+1}(D_m^n)\) contains a torus-fixed point.
\end{proposition}

\begin{proof}
By Lemma~\ref{lem:dicke-semi-invariance}, the orbit
\(\mathbb G_m\cdot p\) is contained in \(C_q(D_m^n)\). Since the condition of multiplicity at least \(q\) is closed, the closure of this orbit is also contained in \(C_q(D_m^n)\).

If \(u_i\neq0\), then
\([u_i:t v_i]=[1:t(v_i/u_i)]\to[1:0]\) as \(t\to0\). If \(u_i=0\), then necessarily \(v_i\neq0\) and \([u_i:t v_i]=[0:1]\) for every \(t\neq0\). This gives the stated limit.
\end{proof}

\begin{remark}
Proposition~\ref{prop:dicke-toric-localization} shows that every nonempty contact level \[ C_q(D_m^n) \] contains at least one torus-fixed point. In particular, the maximal contact order can be determined by comparing the multiplicities at the torus-fixed points. This localization statement does not imply that \(C_q(D_m^n)\) is finite, that all of its irreducible components are toric, or that every point of maximal multiplicity is torus-fixed. It only guarantees the existence of a torus-fixed point in every nonempty contact level. Consequently, the determination of the osculatory depth and the description of the complete maximal contact locus are distinct problems: \[ \mu(D_m^n)+1 = \max_{p\in\Sigma_n} \operatorname{mult}_p(s_{D_m^n}) \] can be computed from the torus-fixed points, whereas the complete geometry of \[ C(D_m^n) = C_{\mu(D_m^n)+1}(D_m^n) \] may contain additional non-fixed points or positive-dimensional components. \end{remark}

We now compute the multiplicity at an arbitrary torus-fixed point. For \(A\subseteq[n]\), denote by \(p_A\) the corresponding vertex and set \(a:=|A|\). On the standard product chart containing \(p_A\), introduce local coordinates
\[
z_i=
\begin{cases}
u_i/v_i,&i\in A,\\
v_i/u_i,&i\notin A,
\end{cases}
\]
and trivialize \(\mathcal O(1,\ldots,1)\) by
\(\tau_A=\prod_{i\in A}v_i\prod_{i\notin A}u_i\).

\begin{lemma}[Multiplicity at a torus-fixed point]
\label{lem:dicke-toric-multiplicity}
For every \(A\subseteq[n]\),
\begin{equation}
\label{eq:dicke-fixed-multiplicity}
\operatorname{mult}_{p_A}(s_{D_m^n})
=
\bigl||A|-(n-m)\bigr|.
\end{equation}
\end{lemma}

\begin{proof}
Fix a term of~\eqref{eq:dicke-associated-section}, indexed by a subset
\(J\subseteq[n]\) with \(|J|=r\). After division by \(\tau_A\), this term becomes the square-free monomial
\[
\prod_{i\in A\setminus J}z_i
\prod_{i\in J\setminus A}z_i.
\]
If \(c:=|A\cap J|\), its total degree is
\(a+r-2c\). The largest possible value of \(c\) is \(\min\{a,r\}\), and therefore the smallest occurring degree is
\[
a+r-2\min\{a,r\}
=
|a-r|.
\]
Distinct subsets \(J\) give distinct square-free monomials, all with the same nonzero coefficient, so the lowest-degree terms cannot cancel. This proves~\eqref{eq:dicke-fixed-multiplicity}.
\end{proof}

\begin{theorem}[Osculatory depth of Dicke states]
\label{thm:dicke-depth}
For every \(0\leq m\leq n\),
\begin{equation}
\label{eq:dicke-depth}
 \mu(D_m^n)
=
\max\{m,n-m\}-1.
\end{equation}
More precisely:
\begin{enumerate}
\item if \(m<n/2\), the unique torus-fixed point of maximal multiplicity is
\(p_\varnothing=([1:0],\ldots,[1:0])\);
\item if \(m>n/2\), the unique torus-fixed point of maximal multiplicity is
\(p_{[n]}=([0:1],\ldots,[0:1])\);
\item if \(n=2m\), both opposite vertices \(p_\varnothing\) and \(p_{[n]}\) have maximal multiplicity \(m\).
\end{enumerate}
\end{theorem}

\begin{proof}
Let
\[
q_{\max}
:=
\max_{p\in\Sigma_n}
\operatorname{mult}_p(s_{D_m^n}).
\]
By Proposition~\ref{prop:dicke-toric-localization}, a contact locus of maximal order contains a torus-fixed point. Hence
\[
q_{\max}
=
\max_{A\subseteq[n]}
\operatorname{mult}_{p_A}(s_{D_m^n}).
\]
Lemma~\ref{lem:dicke-toric-multiplicity} gives
\[
q_{\max}
=
\max_{0\leq a\leq n}|a-r|
=
\max\{r,n-r\}
=
\max\{n-m,m\}.
\]
Since \(\mu(D_m^n)=q_{\max}-1\), formula~\eqref{eq:dicke-depth} follows. The statements concerning the torus-fixed maximizers are obtained by comparing the two endpoint values \(a=0\) and \(a=n\).
\end{proof}

\begin{remark} For \(m=0\) or \(m=n\), the Dicke state is fully separable, and Theorem~\ref{thm:dicke-depth} gives \[ \mu(D_0^n)=\mu(D_n^n)=n-1, \] in agreement with Theorem~\ref{thm:qubit-separable-states}. \end{remark}

\subsection{Asymptotic behavior}
\label{subsec:qubit-asymptotic-behavior}

The preceding formulas allow us to compare the behavior of these families as the number of qubits grows. Since the osculatory depth of an \(n\)-qubit state takes values between \(0\) and \(n-1\), it is natural to normalize it by its maximal possible value.

\begin{definition}[Normalized osculatory depth]
\label{def:normalized-osculatory-depth}
For a nonzero \(n\)-qubit state \(\psi\), \(n\geq2\), we define its \emph{normalized osculatory depth} by
\[
\widehat{\mu}(\psi)
:=
\frac{\mu(\psi)}{n-1}.
\]
Thus
\[
0\leq\widehat{\mu}(\psi)\leq1,
\]
and
\[
\widehat{\mu}(\psi)=1
\quad\Longleftrightarrow\quad
[\psi]\in\Sigma_n.
\]
\end{definition}

\begin{proposition}[Asymptotic comparison of standard families]
\label{prop:asymptotic-comparison-standard-families}
For the families considered above, one has
\[
\widehat{\mu}(\textup{separable})=1,
\qquad
\widehat{\mu}(W_n)
=
\frac{n-2}{n-1}
=
1-\frac{1}{n-1},
\]
while
\[
\widehat{\mu}(GHZ_n)
=
\frac{\lfloor n/2\rfloor-1}{n-1}
\longrightarrow
\frac12.
\]
For Dicke states,
\begin{equation}
\label{eq:normalized-dicke-depth}
\widehat{\mu}(D_m^n)
=
\frac{\max\{m,n-m\}-1}{n-1}.
\end{equation}
In particular, if \(m/n\to\alpha\in[0,1]\) as \(n\to\infty\), then
\[
\widehat{\mu}(D_m^n)
\longrightarrow
\max\{\alpha,1-\alpha\}.
\]

Consequently, balanced Dicke states have normalized depth tending to \(1/2\), as do \(GHZ_n\)-states, whereas \(W_n\)-states have normalized depth tending to \(1\), the maximal value attained by separable states.
\end{proposition}

\begin{proof}
The first three formulas follow from Theorems~\ref{thm:qubit-separable-states}, \ref{thm:qubit-w-states}, and \ref{thm:qubit-ghz-states}. Formula~\eqref{eq:normalized-dicke-depth} follows from Theorem~\ref{thm:dicke-depth}. If \(m/n\to\alpha\), then
\[
\frac{\max\{m_n,n-m_n\}-1}{n-1}
\longrightarrow
\max\{\alpha,1-\alpha\},
\]
which proves the last formula.
\end{proof}



\section{Applications to Four- and Five-Qubit States}
\label{sec:results}
We now turn to several computations for four- and five-qubit states, in order to illustrate how the proposed invariants distinguish entanglement classes. We first summarize, in the form of an algorithm, the calculation already conducted in Section \ref{sec:contact} to obtain the osculatory depth and the contact loci. We then apply our algorithm and show how osculatory depth and contact loci separate the orbits of the four-qubit nullcone. We also consider several examples of five-qubit states.
\subsection{An algorithm to compute the osculatory depth and contact loci}\label{subsec:algorithm}
The computation of osculatory depth and contact loci reduces to elementary operations on multiaffine polynomials. Let \(f_\varepsilon\) denote the local equation of the hyperplane section associated with \(\psi\) in the standard affine chart \(U_\varepsilon\). Since \(f_\varepsilon\) is multiaffine, the contact locus of order \(q\) is locally defined by the vanishing of all square-free partial derivatives of order strictly less than \(q\):
\[
C_q(\psi)\cap U_\varepsilon
=
V\left(
\left\langle
\partial_Jf_\varepsilon:
J\subseteq[n],\ |J|<q
\right\rangle
\right).
\]
Algorithm~\ref{alg:osculatory-depth} computes the contact filtration and the osculatory depth by testing the nonemptiness of these affine algebraic sets. Since \(C_{q+1}(\psi)\subseteq C_q(\psi)\), charts with empty contact locus can be discarded at each step, reducing the number of polynomial systems to be considered.

\begin{algorithm}[htbp]
\caption{Osculatory depth and contact loci}
\label{alg:osculatory-depth}
\begin{algorithmic}[1]
\Require An $n$-qubit state $\psi$
\Ensure Osculatory depth $\mu(\psi)$ and contact loci $C_q(\psi)$

\State $\mathcal A \gets \{0,1\}^n$
\ForAll{$\varepsilon\in\mathcal A$}
    \State Compute the local equation $f_\varepsilon$ of $\psi$
    on $U_\varepsilon$
\EndFor
\For{$q=1,\ldots,n$}
    \State $\mathcal A_q \gets \varnothing$
    \ForAll{$\varepsilon\in\mathcal A$}
        \State $J_{q,\varepsilon}\gets
        \left\langle
        \partial_J f_\varepsilon :
        J\subseteq[n],\ |J|<q
        \right\rangle$
        \If{$J_{q,\varepsilon}\neq\langle 1\rangle$}
            \State Add $(\varepsilon,J_{q,\varepsilon})$
            to $\mathcal A_q$
        \EndIf
    \EndFor
    \If{$\mathcal A_q=\varnothing$}
        \State \Return $\mu(\psi)=q-2$,
        $\{C_1(\psi),\ldots,C_{q-1}(\psi)\}$
    \EndIf
    \State Store the local schemes \(V(J_{q,\varepsilon})\subset U_\varepsilon\), for \(\varepsilon\in\mathcal A_q\) 
    \State Regard these local schemes as a standard-affine atlas of \(C_q(\psi)\)
    \State $\mathcal A\gets
    \{\varepsilon:(\varepsilon,J)\in\mathcal A_q\}$
\EndFor
\State \Return $\mu(\psi)=n-1$,
$\{C_1(\psi),\ldots,C_n(\psi)\}$
\end{algorithmic}
\end{algorithm}
\FloatBarrier

The standard affine cover of the Segre variety
consists of $2^n$ charts. However, the algorithm
does not necessarily process all these charts
at every contact order. Since $C_{q+1}(\psi)\subseteq C_q(\psi)$, a chart can be discarded as soon as its
contact locus becomes empty. Thus, the
number of active charts is non-increasing
as the contact order increases.
On each active chart, the contact conditions
of order $q$ involve $\sum_{j=0}^{q-1}\binom{n}{j}$
square-free partial derivatives. The computational cost therefore depends both on the number of active charts and
on the complexity of the corresponding polynomial systems.

A SageMath implementation of Algorithm~\ref{alg:osculatory-depth} is included in the ancillary files of the arXiv version of this article under the name \texttt{Osculatory\_contact\_sageMath.sage}, together with an accompanying \texttt{README.txt} file. The program performs the computations over an exact base field. It computes the local multiaffine equations, the jet ideals, the osculatory depth, and a standard-affine atlas of the contact filtration. Radicals, Gr\"obner bases, and local minimal primes can also be computed optionally. The implementation determines the nonemptiness and dimension of the contact loci, but its component analysis is chartwise: components occurring in overlapping affine charts are not automatically identified globally. For the examples below, the global irreducible components were identified separately by comparing the local prime ideals on chart overlaps. This additional identification is used only to describe the global geometry of the examples and is not required to compute the osculatory depth.

\subsection{The Four-qubit Nullcone}
The classification of entanglement classes under SLOCC in the four-qubit case has been investigated over the past two decades. A first classification due to Verstraete and his co-authors \cite{verstraete2002four} was published in 2002. It contains 9 families of states, 6 depending on parameters (the number of SLOCC-orbits is infinite in the four-qubit case) but within a given family different choices of parameters produce different types of entanglement (from genuine entangled to separable). Twenty years later a full description was achieved in \cite{dietrich2022classification}. In the meantime several geometric approaches were proposed to describe different strata of entanglement \cite{holweck2014entanglement,holweck2017entanglement}.

The nullcone of the four-qubit Hilbert space is the subset of all states that annihilate all homogeneous SLOCC-invariant polynomials. Equivalently, it can be described as the states $\psi\in \Vn$ such that $0\in \overline{\text{SLOCC}\cdot \psi}$. A detailed geometric investigation of this algebraic variety, defined by the simultaneous vanishing of the homogeneous SLOCC invariants of positive degree was provided in \cite{holweck2014entanglement} and connections with orbit classifications arising in string theory were investigated in \cite{borsten2010four}. This stratification of the nullcone consists of 32 distinguished SLOCC orbits. Up to permutations of the qubits, these orbits fall into eight distinct orbit types. Table~\ref{tab:four-qubit-nullcone} shows how the calculation of \(\mu\) and of the higher contact loci separates those $8$ types of entanglement patterns.

The global component identifications were obtained by exact computer-algebra calculations on the standard affine cover. Because the corresponding Gröbner bases and chart-transition calculations are lengthy and do not contribute conceptually to the argument, they are omitted.

\begin{table}[htbp]
\centering
\scriptsize
\setlength{\tabcolsep}{2.2pt}
\renewcommand{\arraystretch}{1.18}

\begin{tabularx}{\textwidth}{@{}p{2.35cm} p{4.15cm} C{0.45cm} Y Y Y@{}}
\toprule
\textbf{Orbit type}
& \textbf{Representative $\psi$}
& $\boldsymbol{\mu}$
& $\boldsymbol{(C_2)_{\mathrm{red}}}$
& $\boldsymbol{(C_3)_{\mathrm{red}}}$
& $\boldsymbol{(C_4)_{\mathrm{red}}}$ \\
\midrule

\rowcolor{depthone}
\multicolumn{6}{@{}l@{}}{\rule{0pt}{3.5ex}\textbf{Depth 1\quad second-order contact}} \\

\textbf{VIII.} Three-factor osculation
& $\lvert0001\rangle+\lvert1100\rangle+\lvert1010\rangle+\lvert0110\rangle$
& 1 & $\{p\}$ & $\varnothing$ & $\varnothing$ \\

\textbf{VII.} Tangents along a ruling
& $\lvert0100\rangle+\lvert0001\rangle+\lvert1100\rangle+\lvert1010\rangle$
& 1 & One ruling line $\mathcal L_1$ & $\varnothing$ & $\varnothing$ \\

\textbf{VI.} One-pair osculation
& $\lvert1100\rangle+\lvert0010\rangle+\lvert0001\rangle$
& 1 & Two ruling lines $\mathcal L_1\cup_p\mathcal L_2$ & $\varnothing$ & $\varnothing$ \\

\textbf{V.} $\mathrm{GHZ}_3\otimes\lvert0\rangle$
& $\lvert0000\rangle+\lvert1110\rangle$
& 1 & Smooth del Pezzo surface $S_6$ & $\varnothing$ & $\varnothing$ \\

\rowcolor{depthtwo}
\multicolumn{6}{@{}l@{}}{\rule{0pt}{3.5ex}\textbf{Depth 2\quad third-order contact}} \\

\textbf{IV.} $W_4$
& $\lvert1000\rangle+\lvert0100\rangle+\lvert0010\rangle+\lvert0001\rangle$
& 2
& Four ruling lines $\displaystyle\bigcup_{i=1}^{4}\mathcal L_i$ through $p$
& $\{p\}$ & $\varnothing$ \\

\textbf{III.} $W_3\otimes\lvert0\rangle$
& $\lvert1000\rangle+\lvert0100\rangle+\lvert0010\rangle$
& 2
& Nodal del Pezzo surface $S_6^{A_1}\cup_p\mathcal L_4$; the line meets the surface at its node
& $\{p\}$ & $\varnothing$ \\

\textbf{II.} $\mathrm{Bell}_2\otimes\lvert00\rangle$
& $\lvert0000\rangle+\lvert1100\rangle$
& 2
& Three rational surfaces $R_4\cup R'_4\cup Q_2$, of degrees $4,4,2$
& Conic $\Gamma$ & $\varnothing$ \\

\rowcolor{depththree}
\multicolumn{6}{@{}l@{}}{\rule{0pt}{3.5ex}\textbf{Depth 3\quad fourth-order contact}} \\

\textbf{I.} Fully separable
& $\lvert0000\rangle$
& 3
& Six coordinate Segre quadrics $\displaystyle\bigcup_{i<j}Q_{ij}$
& $\displaystyle\bigcup_{i=1}^{4}\mathcal L_i$
& $\{p\}$ \\

\bottomrule
\end{tabularx}
\caption{Osculatory depth and reduced higher contact loci for the eight
four-qubit nullcone orbit types, up to permutations of the qubits.}
\label{tab:four-qubit-nullcone}
\end{table}

\FloatBarrier
\subsection{Five-qubit computation}
To illustrate the method in the five-qubit case, we compute the osculatory depth and maximal contact loci of five states appearing in the literature \cite{brown2005searching,osterloh2006entanglement, luque2006algebraic}.

The representatives used in the calculations are
\begin{align*}
 B_5={}&
 \lvert00100\rangle-\lvert00111\rangle
 +\lvert01001\rangle-\lvert01010\rangle\\
 &+\lvert10000\rangle+\lvert10011\rangle
 +\lvert11101\rangle+\lvert11110\rangle,\\
 \Psi_2={}&\lvert00000\rangle+\lvert11111\rangle,\\
 \Psi_4={}&\lvert11111\rangle+\lvert11100\rangle
 +\lvert00010\rangle+\lvert00001\rangle,\\
 \Psi_5={}&\sqrt2\,\lvert11111\rangle+\lvert11000\rangle
 +\lvert00100\rangle+\lvert00010\rangle+\lvert00001\rangle,\\
 \Psi_6={}&\sqrt3\,\lvert11111\rangle+\lvert10000\rangle
 +\lvert01000\rangle+\lvert00100\rangle
 +\lvert00010\rangle+\lvert00001\rangle.
\end{align*}

\begin{table}[htbp]
\centering
\scriptsize
\renewcommand{\arraystretch}{1.22}
\setlength{\tabcolsep}{2.5pt}

\begin{tabularx}{\textwidth}{@{}p{1.25cm} C{0.55cm} C{1.45cm} C{2.05cm} Y@{}}
\toprule
\rowcolor{depthone}
\textbf{State}
& $\boldsymbol{\mu}$
& $\boldsymbol{\dim C(\psi)}$ & $\boldsymbol{\#\mathrm{Irr}(C(\psi)_{\mathrm{red}})}$ & \textbf{Geometry of $\boldsymbol{C(\psi)_{\mathrm{red}}}$} \\
\midrule

$B_5$
& $0$
& $4$
& $1$
& Smooth hyperplane section $C_1=Z(s_{B_5})$ of $(\Sigma_5)$; $C_2=\varnothing$. \\[1mm]

$\Psi_2$
& $1$
& $1$
& $30$
& Union of $30$ coordinate lines: six of multidegree $e_i$ for each $i=1,\ldots,5$. \\[1mm]

$\Psi_4$
& $1$
& $1$
& $18$
& Union of $12$ coordinate lines and six smooth rational $(1,1)$ curves in factors $4,5$. There are four lines of each multidegree $e_1,e_2,e_3$; the other six components have multidegree $(0,0,0,1,1)$. \\[1mm]

$\Psi_5$
& $1$
& $1$
& $3$
& $E_{01}\sqcup E_{10}\sqcup\{p_{11000}\}$: two isomorphic smooth genus-one curves, each of multidegree $(0,0,2,2,2)$, and one isolated point. The component dimensions are $1,1,0$. \\[1mm]

$\Psi_6$
& $1$
& $0$
& $10$
& Ten reduced torus-fixed points $p_\varepsilon$ with $|\varepsilon|=2$; the scheme has length $10$. \\

\bottomrule
\end{tabularx}

\caption{Osculatory depth and maximal contact geometry for five selected five-qubit states. For $\Psi_2,\Psi_4,\Psi_5,\Psi_6$, the maximal locus is $C_2$ and $C_3=\varnothing$. Here \(\dim C(\psi)\) denotes the maximum of the dimensions of its irreducible components; in particular, \(C(\Psi_5)\) is not equidimensional. Here $\#\mathrm{Irr}$ counts global irreducible components, $e_i$ is the $i$-th standard basis vector of $\mathbb Z^5$, and $p_\varepsilon$ has $i$-th factor $[1:0]$ or $[0:1]$ according as $\varepsilon_i=0$ or $1$. The five-qubit states are denoted by
$\Psi_2$, $\Psi_4$, $\Psi_5$, and $\Psi_6$,
following Osterloh and Siewert~\cite{osterloh2006entanglement}.
These correspond, respectively, to
$\Phi_1$, $\Phi_2$, $\Phi_3$, and $\Phi_4$
in the notation of Luque and
Thibon~\cite{luque2006algebraic}.}
\label{tab:five-qubit-contact}
\end{table}

For each state, we express $s_\psi$, the hyperplane section associated with $\psi$, as a multiaffine polynomial
$f_\varepsilon$ on each of the $2^5=32$ standard affine charts of
$\Sigma_5$ and compute, in exact arithmetic, the jet ideals
\[
 J_q(f_\varepsilon)
 =\bigl\langle\partial_J f_\varepsilon :
        J\subseteq[n],\ |J|<q\bigr\rangle.
\]

Unit-ideal tests determine when $C_q$ becomes empty, while radical and local minimal-prime computations provide a standard-affine atlas of the reduced contact locus. Global component counts, multidegrees, genera, and smoothness properties require additional homogeneous and multigraded computations. For $B_5$,
all first-jet ideals $J_2$ are unit ideals, so the hyperplane section
is smooth and $\mu=0$. The other four states satisfy
$C_2\ne\varnothing$ and $C_3=\varnothing$, hence all have depth one.
Their contact loci nevertheless distinguish them: they consist,
respectively, of thirty coordinate lines, eighteen rational curves,
two elliptic curves together with an isolated point, and ten points.
These examples show that dimension, number of components, genus,
multidegree and purity of dimension provide geometric information
beyond osculatory depth alone.

\subsection{Non-completeness of higher contact data}
\label{subsec:non-completeness-contact-data}

The first contact locus \(C_1(\psi)=s_\psi\) retains the defining
hyperplane section and therefore determines the projective state
\([\psi]\). We show that the truncated contact data
\[
\bigl(C_q(\psi)\bigr)_{q\geq2}
\]
do not separate SLOCC orbits.

Consider the one-parameter family
\begin{equation}
\label{eq:noncomplete-family}
\psi_r
=
e_{\varnothing}+e_{[4]}
+r\bigl(e_{12}+e_{34}\bigr),
\qquad r\in\mathbb C.
\end{equation}
The associated hyperplane section of
\(\Sigma_4\simeq(\mathbb P^1)^4\) is defined by
\begin{equation}
\label{eq:noncomplete-section}
s_r
=
u_1u_2u_3u_4+v_1v_2v_3v_4
+r\bigl(u_1u_2v_3v_4+v_1v_2u_3u_4\bigr).
\end{equation}
Set
\[
U_{12}:=u_1u_2,
\qquad
V_{12}:=v_1v_2,
\qquad
U_{34}:=u_3u_4,
\qquad
V_{34}:=v_3v_4.
\]
Then
\begin{equation}
\label{eq:noncomplete-block-form}
s_r
=
\begin{pmatrix}U_{12}&V_{12}\end{pmatrix}
Q_r
\begin{pmatrix}U_{34}\\V_{34}\end{pmatrix},
\qquad
Q_r=
\begin{pmatrix}
1&r\\
r&1
\end{pmatrix}.
\end{equation}

For \(\varepsilon\in\{0,1\}^4\), let \(p_\varepsilon\) denote the
torus-fixed point whose \(i\)-th component is \([1:0]\) if
\(\varepsilon_i=0\) and \([0:1]\) if \(\varepsilon_i=1\).

\begin{proposition}
\label{prop:constant-higher-contact-loci}
For every
\[
r\in\mathbb C\setminus\{0,1,-1\},
\]
one has
\[
\mu(\psi_r)=1.
\]
Moreover, $C_2(\psi_r)$ is a reduced
zero-dimensional scheme of length four, with
\begin{equation}
\label{eq:noncomplete-C2}
\operatorname{Supp}(C_2(\psi_r))
=
\{p_{1010},p_{1001},p_{0110},p_{0101}\},
\end{equation}
and 
\[
C_q(\psi_r)=\varnothing
\qquad\text{for every }q\geq3.
\]
Consequently, the collection
\[
\bigl(C_q(\psi_r)\bigr)_{q\geq2}
\]
is independent of $r$, even
scheme-theoretically.
\end{proposition}

\begin{proof}
Since
\[
\det Q_r=1-r^2\neq0,
\]
the first-derivative equations determine the support of
\(C_2(\psi_r)\). If neither \((u_3,u_4)\) nor \((v_3,v_4)\) is the zero
pair, the derivatives with respect to the third and fourth factors give
\[
Q_r
\begin{pmatrix}
U_{12}\\
V_{12}
\end{pmatrix}
=0.
\]
Hence
\[
U_{12}=V_{12}=0.
\]
Exchanging the two pairs of factors gives similarly
\[
U_{34}=V_{34}=0.
\]

No additional solutions occur on the coordinate boundary when
\(r\neq0\). For instance, if \(u_3=u_4=0\), then \(V_{34}\neq0\), and
the derivatives with respect to the first two factors would force
\[
u_1=u_2=v_1=v_2=0,
\]
which is impossible in \((\mathbb P^1)^2\). The remaining exceptional
cases follow by symmetry. Therefore
\[\operatorname{Supp}(C_2(\psi_r))
=
\{p_{1010},p_{1001},p_{0110},p_{0101}\}.
\]

It remains to verify that each of these four points is an isolated solution of the first-order contact equations. In the affine chart
centered at \(p_{1010}\), a local equation is
\begin{equation}
\label{eq:noncomplete-local-equation}
f_r
=
z_1z_3+z_2z_4+r(z_1z_4+z_2z_3).
\end{equation}
Its gradient is
\[
\nabla f_r
=
\bigl(
z_3+rz_4,\,
rz_3+z_4,\,
z_1+rz_2,\,
rz_1+z_2
\bigr).
\]
Since \(Q_r\) is invertible, these four linear forms generate the
maximal ideal. Thus
\[
J_2(f_r)
=
\left(
f_r,
\frac{\partial f_r}{\partial z_1},
\ldots,
\frac{\partial f_r}{\partial z_4}
\right)
=
(z_1,z_2,z_3,z_4).
\]
Since $J_2(f_r)$ is the maximal ideal
$(z_1,z_2,z_3,z_4)$, the local contact
scheme at $p_{1010}$ is reduced and
has length one. The same calculation applies to the
other three points by symmetry.
Since these are the only points in
the support of $C_2(\psi_r)$, it follows
that $C_2(\psi_r)$ is a reduced
zero-dimensional scheme of length four.
Its scheme structure is therefore
independent of $r$.

Finally, \(f_r\) is a nonzero homogeneous quadratic polynomial, so its
multiplicity at the origin is exactly two. The same holds at each point
of \(C_2(\psi_r)\). Since
\[
C_3(\psi_r)\subseteq C_2(\psi_r),
\]
we obtain
\[
C_q(\psi_r)=\varnothing
\qquad\text{for every }q\geq3.
\]
Therefore
\[
\max_{p\in\Sigma_4}\operatorname{mult}_p(s_r)=2,
\qquad
\mu(\psi_r)=1.
\]
\end{proof}

We now show that the common higher contact data do not determine the
SLOCC orbit. We use the four-qubit relative invariants \(H\) and \(M\)
in the conventions of \cite{luque2003polynomial}, where \(M\) denotes
the determinant of the \(13|24\) flattening, with rows indexed by
\((i_1,i_3)\) and columns by \((i_2,i_4)\), both ordered as
\[
00,\ 01,\ 10,\ 11.
\]
For the family~\eqref{eq:noncomplete-family}, direct substitution gives
\[
H(\psi_r)=1+r^2,
\qquad
\operatorname{Flat}_{13|24}(\psi_r)
=
\operatorname{diag}(1,r,r,1),
\]
and therefore
\[
M(\psi_r)=r^2.
\]

Under
\[
g=A_1\otimes A_2\otimes A_3\otimes A_4
\in\operatorname{GL}(2,\mathbb C)^{\times4},
\]
these relative invariants satisfy
\[
H(g\psi)=\chi(g)H(\psi),
\qquad
M(g\psi)=\chi(g)^2M(\psi),
\qquad
\chi(g):=\prod_{i=1}^4\det A_i.
\]
Consequently,
\begin{equation}
\label{eq:noncomplete-rational-invariant}
\mathcal J(\psi)
:=
\frac{M(\psi)}{H(\psi)^2}
\end{equation}
is a projective SLOCC invariant on the open subset \(H\neq0\).

\begin{theorem}[Non-completeness]
\label{thm:non-completeness-higher-contact-data}
The truncated contact data
\[
[\psi]
\longmapsto
\bigl(C_q(\psi)\bigr)_{q\geq2}
\]
do not separate four-qubit SLOCC orbits.
\end{theorem}

\begin{proof}
Consider
\[
\psi_2
=
e_{\varnothing}+e_{[4]}+2(e_{12}+e_{34})
\]
and
\[
\psi_3
=
e_{\varnothing}+e_{[4]}+3(e_{12}+e_{34}).
\]
By Proposition~\ref{prop:constant-higher-contact-loci}, these states
have the same osculatory depth and satisfy
\[
C_q(\psi_2)=C_q(\psi_3)
\qquad\text{for every }q\geq2
\]
as closed subschemes of $(\mathbb P^1)^4$.

On the other hand,
\[
\mathcal J(\psi_r)
=
\frac{r^2}{(1+r^2)^2}
\qquad
\text{whenever }r^2\neq-1.
\]
In particular,
\[
\mathcal J(\psi_2)=\frac4{25}
\neq
\frac9{100}=\mathcal J(\psi_3).
\]
Hence \(\psi_2\) and \(\psi_3\) are not SLOCC-equivalent.
\end{proof}

\begin{remark}
Proposition~\ref{prop:constant-higher-contact-loci}
shows that the failure of completeness
persists even at the scheme-theoretic level. Indeed, for all
$r\in\mathbb C\setminus\{0,1,-1\}$,
the second contact scheme $C_2(\psi_r)$
consists of the same four reduced points,
each of local length one, while
$C_q(\psi_r)=\varnothing$ for every
$q\geq 3$. Thus, even the complete collection of
higher contact schemes of order at least
two does not determine the SLOCC orbit. Higher contact loci therefore provide a nontrivial geometric stratification,
but not a complete system of SLOCC
invariants.
\end{remark}

\section{Conclusion and perspectives}
\label{sec:conclusion}

In this work, we introduced osculatory depth and higher contact loci as SLOCC-invariant geometric data for pure multiqubit states. The equivariant self-duality of the standard $\operatorname{SL}_2(\mathbb C)$-module identifies the higher-dual filtration of the Segre variety with its osculating filtration, read in the opposite direction. Osculatory depth records the maximal order of contact between the hyperplane associated with a state and the Segre variety of fully separable states, while the corresponding contact loci retain the geometry of the separable points at which this contact occurs.

The examples considered here show that these two levels of information are complementary. For three qubits, maximal contact loci distinguish the $W$ orbit from the biseparable orbit types, although these states have the same osculatory depth. In the four-qubit nullcone, states of fixed depth are further separated by contact loci ranging from isolated points and ruling lines to conics and rational or del Pezzo surfaces. The five-qubit examples likewise exhibit contact loci with different dimensions, numbers of irreducible components, multidegrees, genera, and purity properties. These computations indicate that the geometry of the contact locus contains information that is invisible at the level of the maximal contact order alone.

For the standard families, the closed formulas obtained in this paper also clarify the asymptotic meaning of osculatory depth. The normalized depth of $W_n$ tends to one, whereas those of $GHZ_n$ and balanced Dicke states tend to one half. Osculatory depth should therefore not be interpreted as an entanglement measure in the operational sense. Rather, it quantifies how deeply the hyperplane associated with a state enters the higher-dual filtration of the Segre variety. The contact locus supplements this numerical position by recording the geometry of the separable states at which the corresponding maximal contact is attained.

The family
\[
\psi_r
=
e_\varnothing+e_{[4]}+r(e_{12}+e_{34})
\]
also provides a precise limitation of these invariants. On a nonempty Zariski-open subset of the parameter line, all contact loci of order at least two are constant, whereas the rational SLOCC invariant
$\mathcal J(\psi_r)
=
\frac{r^2}{(1+r^2)^2}$  varies with $r$. Higher contact loci thus define a nontrivial and computable SLOCC-invariant stratification, but they do not form a complete system of invariants. Their natural role is instead to complement polynomial invariants, normal-form methods, and the geometry of orbit closures.

A first problem suggested by the present results is to determine the complete geometry of the contact loci of Dicke states. For
\[
D_m^n
=
\sum_{\substack{I\subseteq[n]\\ |I|=m}}e_I,
\]
we proved that
\[
\mu(D_m^n)
=
\max\{m,n-m\}-1
\]
and identified the torus-fixed points at which the maximal multiplicity is attained. This determines the maximal contact order, but not the full maximal contact locus
\[
C(D_m^n)
=
C_{\max\{m,n-m\}}(D_m^n).
\]

It remains to determine whether this locus contains positive-dimensional components, to describe its irreducible decomposition, and to compute the dimensions, multidegrees, singularities, and incidence relations of its components. The symmetric-group action on $D_m^n$ should provide an effective reduction of the corresponding jet equations to orbit representatives, making this problem accessible beyond the first low-qubit cases.

Matroid-supported states provide a complementary combinatorial direction. When the coefficients factor compatibly with a direct-sum decomposition
\[ M=M_1\oplus\cdots\oplus M_c, \] 
the corresponding state decomposes as a tensor product and local multiplicities can be computed factor by factor. Detecting these decompositions before elimination or Gr\"obner-basis computations should therefore provide an effective preprocessing step. For connected factors, one may instead exploit matroid duality, deletion and contraction, and the action of $\operatorname{Aut}(M)$ on the affine charts. Understanding the behavior of osculatory depth and contact loci under these operations may connect higher contact geometry with combinatorial decompositions of multipartite states.

Finally, the scheme structure of the jet-defined contact loci may retain information that is lost after reduction. Embedded components, local lengths, and nilpotent structure could therefore refine the dimensions, multidegrees, and reduced decompositions considered here. Together with symmetry-adapted affine charts, multigraded Gr\"obner bases, and modular computations, this scheme-theoretic refinement provides a concrete direction for improving both the sensitivity and the computational efficiency of the method.

The central distinction established in this work remains unchanged: osculatory depth records the maximal order of contact with the Segre variety of fully separable states, whereas higher contact loci record the geometry of the separable points realizing that contact. The two constructions should thus be viewed not as a complete replacement for existing SLOCC invariants, but as a geometric complement capable of revealing orbit distinctions and degenerations that are not immediately visible from polynomial invariants alone.

\section*{AI Disclosure}

AI tools were used to proofread and polish this paper as well as to correct the code of the ancillary files. All contents are the full responsibility of the authors.
\bibliographystyle{unsrt}
\bibliography{biblio}

\end{document}